\documentclass[sigconf,nonacm]{acmart}

\AtBeginDocument{}
\setcopyright{none}
\acmDOI{}
\acmISBN{}

\usepackage[most]{tcolorbox} 
\usepackage{marvosym} 

\definecolor{panelBack}{HTML}{F1F4F7}
\definecolor{panelRule}{RGB}{130,136,145}
\newtcolorbox{topmatterBox}{
    enhanced,
    colback=panelBack,
    colframe=panelBack,
    boxrule=0pt,
    frame hidden,
    arc=3mm,
    boxsep=0pt,
    left=6mm, right=6mm, top=5mm, bottom=4mm,
    before skip=4mm, after skip=0mm,
    notitle
}
\newcommand{\headerlogo}{%
  \includegraphics[trim={32.8 43.5 23.4 42.3}, clip,
                   height=4mm]{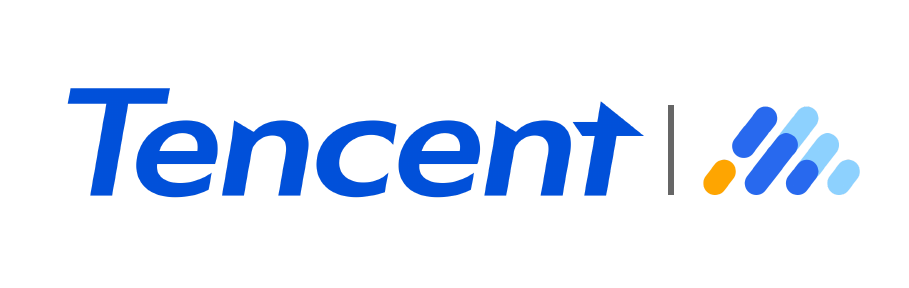}}

\newcommand{\panelnamefont}{\normalsize\bfseries}
\newcommand{\panelaffilfont}{\small}
\newcommand{\panelmailfont}{\ttfamily\footnotesize}
\makeatletter
\newbox\TKF@titlebx
\let\@mktitle\@mktitle@i
\def\@titlefont{\Huge\bfseries}
\def\@mkauthors{\global\setbox\TKF@titlebx=\box\mktitle@bx}
\def\@mkteasers{%
  \global\setbox\mktitle@bx=\vbox{%
    \hsize=\textwidth \linewidth=\textwidth \columnwidth=\textwidth
    \noindent\headerlogo\par
    \vskip 1.25mm 
    {\color{panelRule}\hrule height 1.2pt}%
    \vskip 4.75mm 
    \box\TKF@titlebx
    \begin{topmatterBox}
      \setlength{\parindent}{0pt}
      \authorpanel               
      \medskip
      \noindent\ignorespaces\@abstract\par  
      \ifx\@keywords\@empty\else
        \medskip\noindent{\bfseries\keywordsname:} \@keywords\par
      \fi
      \medskip
      {\color{panelRule}\hrule height 0.4pt}%
      \smallskip
      \noindent{\small\authornotepanel}\par
    \end{topmatterBox}
    \vskip 3.5mm 
  }%
  \global\let\TKF@concepts\@concepts
  \global\let\TKF@keywords\@keywords
  \global\let\@mkabstract\@empty
  \global\@ACM@printccsfalse
  \global\let\@concepts\@empty
  \global\let\@keywords\@empty}
\let\TKF@printendtopmatter\@printendtopmatter
\def\@printendtopmatter{%
  \global\let\@concepts\TKF@concepts
  \global\let\@keywords\TKF@keywords
  \hypersetup{pdfsubject={\@concepts}, pdfkeywords={\@keywords}}%
  \TKF@printendtopmatter}
\makeatother

\usepackage{pgfplots}
\pgfplotsset{compat=1.18}
\usepackage{subcaption}
\usepackage{multirow}
\usepackage[normalem]{ulem}
\usepackage{enumitem}
\title[]{RecFormer: Unified Feature Interaction and Sequence Modeling from Co-Scaling to Industrial Serving}

\newcommand{\authorpanel}{}
\newcommand{\authornotepanel}{}
\renewcommand{\authorpanel}{%
  {\panelnamefont Tingyu Jiang$^*$, Yuan Le$^*$, Jianyang Zhai$^*$, Yang Feng$^*$, Xiongwen Yang$^*$, Chunwen Pan, Xin Xiong, Bin Hu, Kai Fu, Yunxing Xin, Chenhao Qiu, Tianxing Bu, Chengrui Zhang, Ling Chen, Zikai Xu, Zidong Gao, Chen Cai, Yufan Bai, Wei Wei, Xinyu Lv, Jianan Wang, Zeen Xu, Shijie Quan, Zexuan Cheng, Yuan Wang, Shudong Huang, Yue Liu, Xiangyu Zhang, Luxin Zhang$^{\dagger}$, Anan Liu$^{\dagger}$, Jiulong You$^{\dagger}$, Jun Zhang, Lifeng Wang$^{\dagger}$, Zhaoren Wu$^{\dagger}$, Jie Jiang} \\[0.45em]
  {\panelaffilfont Tencent Inc., Shenzhen, China} \\[0.3em]
  {\panelmailfont \{travisjiang, yuanle, utemzhai, jimmyyfeng, captainyang, dereklzhang, ananliu, apolloyou, fandywang, jasonzrwu\}@tencent.com}\par
}
\renewcommand{\authornotepanel}{%
  $^*$Equal contribution. \quad $^{\dagger}$Core contributors.
}



\begin{document}
\begin{abstract}
\textbf{Abstract.}
Industrial ranking models increasingly unify feature interaction and sequence modeling to scale dense capacity and sequence length. Yet most existing unified backbones struggle to handle heterogeneous fields and multi-domain histories while balancing efficiency with bidirectional information flow, often incurring high complexity or behavioral noise. We propose \textbf{RecFormer}, a unified Encoder--Decoder architecture designed for dense--sequence co-scaling and industrial serving. A Domain-Aware Sequence Encoder (DASE) applies domain-specific attention to each behavior domain without candidate conditioning for efficient encoding, while a Target-Aware Sequence Encoder (TASE) updates compact Seq Memory Tokens condensed from long histories with candidate feedback. A Sequence Decoder then reads both encoded sequences and Seq Memory Tokens into heterogeneous non-sequential tokens for scalable feature interaction. We co-design this architecture with training and serving optimizations such as ragged operators, agentic kernel fusion, user-shared precomputation, and mixed-precision inference. Experiments on public benchmarks and an industrial advertising dataset show that RecFormer outperforms prior baselines and scales steadily with dense capacity and sequence length. In production, multi-channel distillation transfers knowledge from an 11.5B offline teacher to a 3.5BA1.9B student with 12K sequences for online serving. Deployed to full traffic in Weixin Video Accounts Ads pCVR without increasing serving cost, RecFormer-1.1B achieves a +2.16\% GMV lift over MixFormer-1.1B, and scaling further to RecFormer-3.5BA1.9B adds another +3.12\% GMV lift with higher serving throughput.
\end{abstract}


\maketitle
\raggedbottom

\section{Introduction}
\label{sec:introduction}

Industrial advertising ranking systems process two types of inputs: heterogeneous non-sequential features, such as user profiles, context, and candidate-ad features, and multi-domain user behavior sequences. The prevailing approach models non-sequential fields with feature interaction networks~\cite{guo2017deepfm,wang2017dcn,zhang2024wukong,zhu2025rankmixer,jiang2026tokenmixerlarge} and behavior histories with sequence encoders~\cite{zhou2018din,kang2018sasrec,chai2025longer,guan2025stca,chen2026rest}, then combines their representations at a late stage. In this design, the interaction network only receives compressed sequence representations, limiting its ability to capture fine-grained relationships between historical behaviors and candidate features.

This bottleneck becomes more pronounced as recommendation models pursue Joint Scaling in two directions. Sequence Scaling extends behavior histories to capture richer user interests, while Dense Scaling increases model capacity to learn more complex feature interactions. As longer histories provide more behavioral information, the limited interaction between the two modules increasingly restricts how much of this information larger models can exploit. This has motivated recent work to model non-sequential features and behavior sequences jointly within a unified backbone~\cite{zeng2024interformer,han2025mtgr,zhang2025onetrans,huang2026hyformer,huang2026mixformer,hou2026kunlun,chen2026uniformer,zheng2026helix}.

Despite this progress, most existing unified backbones still face two major limitations. First, their architectures overlook structural differences across feature modalities and behavior domains. MTGR, OneTrans, and TokenFormer merge non-sequential fields and behavior sequences into a single self-attention stream~\cite{han2025mtgr,zhang2025onetrans,zhou2026tokenformer}, while MixFormer and HyFormer apply the same reading and interaction scheme across behavior domains despite their differing sparsity, noise levels, and dependency ranges~\cite{huang2026mixformer,huang2026hyformer}. Second, while unidirectional designs such as HELIX~\cite{zheng2026helix} sacrifice reverse information flow for efficiency, bidirectional designs such as InterFormer and Kunlun couple non-sequential features directly with full-length raw behavior sequences, so that candidate-side features update the sequence states in place~\cite{hou2026kunlun,zeng2024interformer}. Writing candidate information back into long raw sequences at every layer raises FLOPs, injects behavioral noise into feature interaction, and makes user-side sequence states candidate-dependent. As a result, existing unified backbones struggle to balance computational efficiency with bidirectional information flow, hindering efficient scaling and deployment in industrial ranking.

To address these limitations, we propose RecFormer, a unified Encoder--Decoder recommendation backbone that tailors sequence modeling and feature interaction to their respective characteristics while connecting them within each block. For Sequence Scaling, RecFormer uses Domain-Aware Sequence Decoder (DASE) to model dependencies within each behavior domain independently of the candidate. Specifically, DASE uses full self-attention for sparse, low-noise primary-domain (ad) sequences to capture long-range dependencies, and local sparse attention for longer, noisier auxiliary-domain (non-ad) sequences to focus on local context and reduce unnecessary computation. To enable reverse information flow without writing candidates back into full-length raw sequences, RecFormer condenses long histories segment by segment under candidate guidance into a compact Personalized Memory Summary Sequence composed of Seq Memory Tokens, preserving relevant patterns while filtering out raw-sequence noise. Inside each block, a Target-Aware Sequence Decoder (TASE) updates these Seq Memory Tokens with non-sequential features without altering raw sequence states, into which no non-sequential information flows; the sequences of different domains likewise never interact directly, meeting only in these summaries, so that cross-sequence dependency is modeled on a compact representation rather than on the full histories.

As longer histories provide richer behavioral information, the model also needs greater capacity to make effective use of it. RecFormer applies Dense Scaling directly within the compact space of non-sequential tokens (Non-Seq Tokens) and Seq Memory Tokens. For Non-Seq Token construction, it allocates more representation space to important fields while capturing combinations across fields. Within each block, the Sequence Decoder reads both the DASE-encoded raw sequences and the updated Seq Memory Tokens into the Non-Seq Tokens, then performs heterogeneous feature interaction. Paired with TASE, this design achieves bidirectional information exchange through compact memory representations at much lower FLOPs and noise. A Per-Token Sparse Mixture-of-Experts (PerToken-SMoE) further increases modeling capacity, using shared experts for common patterns and routed experts for token-specific patterns, allowing Dense Scaling to exploit longer behavior histories more effectively.

While this architecture enables Joint Scaling with reusable user-side computation, deploying it at industrial scale still faces two practical challenges: high training cost over long, variable-length sequences~\cite{ding2026ultrahstu} and strict online latency budgets when scoring hundreds of candidates per request~\cite{lu2026computeonce,xiong2026llatte}. On the training side, RecFormer uses end-to-end ragged operators and structured masked FlashAttention to eliminate padding and masked attention waste, paired with agentic kernel fusion and sparse compilation to lower operator and embedding overhead. On the serving side, because DASE encodes raw sequence states independently of candidate ads, RecFormer uses user-shared precomputation to compute and reuse user-side sequence states across candidates and requests, alongside indexed value broadcast and layer-aware mixed-precision inference that keep online latency within budget.

These optimizations reduce computational overhead, but directly serving the largest model remains costly under production latency limits. RecFormer therefore pairs a large production teacher (up to 11.5B parameters and 12K-length sequences) with multi-channel distillation aligning both logits and hidden states, transferring its capacity to a compact 3.5BA1.9B student for online serving (12K-length sequences, 34\% inference MFU). With infra \& model co-design, RecFormer completes two successive full-traffic rollouts in Weixin Video Accounts Ads pCVR without increasing serving cost. RecFormer-1.1B achieves a +2.16\% GMV lift over MixFormer-1.1B, and upgrading further to RecFormer-3.5BA1.9B adds another +3.12\% GMV lift with higher serving throughput. The main contributions of this paper are as follows:

\begin{itemize}
\item We propose RecFormer, a unified recommendation architecture that jointly supports Dense Scaling and Sequence Scaling across heterogeneous non-sequential fields and multi-domain behavior sequences, while balancing computational efficiency with bidirectional information flow.
\item We present an infra \& model co-design for RecFormer that bridges large-scale unified modeling and industrial deployment, pairing efficient long-sequence training and reusable multi-candidate serving with multi-channel teacher distillation to achieve full-traffic rollout without increasing online serving cost.
\item We empirically demonstrate sustained Joint Scaling up to an 11.5B teacher and 12K-length sequences without early saturation. RecFormer outperforms strong baselines on public and industrial benchmarks, and successive full-traffic rollouts deliver a +2.16\% GMV lift from MixFormer-1.1B to RecFormer-1.1B and an additional +3.12\% GMV lift when scaling to the distilled RecFormer-3.5BA1.9B student.
\end{itemize}

\section{Related Work}
\label{sec:related}

\subsection{Feature Interaction and Dense Scaling}
\label{sec:related-feature}

Feature interaction models aim to capture high-order combinatorial relations among user, candidate, and context fields. Early approaches rely on structured inductive biases. FM models second-order interactions via inner products of latent vectors~\cite{rendle2010fm}, DeepFM combines factorization machines with deep neural networks~\cite{guo2017deepfm}, xDeepFM introduces explicit vector-wise crossing~\cite{lian2018xdeepfm}, and DCN constructs bounded-degree cross features layer by layer~\cite{wang2017dcn}. While effective at moderate scales, these architectures saturate quickly as model width and depth grow. More recent work shifts toward scalable dense ranking backbones. Wukong stacks factorization machines with width and depth scaling strategies~\cite{zhang2024wukong}, RankMixer and TokenMixer-Large scale industrial ranking models through Token Mixing~\cite{zhu2025rankmixer,jiang2026tokenmixerlarge}, and RankUp improves the representational capacity of large-scale advertising models from a high-rank perspective~\cite{chen2026rankup}. Although these methods advance Dense Scaling, they focus on non-sequential fields and typically treat behavior histories as compressed external inputs, leaving joint modeling with multi-domain long sequences outside their scope.

\subsection{Sequence Modeling and Scaling}
\label{sec:related-seq}

Sequential recommendation models characterize how user interests evolve across historical behaviors. Early designs such as GRU4Rec~\cite{hidasi2015gru4rec}, DIN~\cite{zhou2018din}, DIEN~\cite{zhou2019dien}, SASRec~\cite{kang2018sasrec}, and BERT4Rec~\cite{sun2019bert4rec} model behavior sequences through recurrent states, target-conditioned attention, interest evolution, and Transformer self-attention. As industrial behavior histories continue to lengthen, recent studies focus on scaling long-sequence modeling efficiently. LONGER investigates the scaling behavior of long-sequence models~\cite{chai2025longer}, STCA achieves linear length complexity via stacked target-to-history cross-attention and request-level batching~\cite{guan2025stca}, ReST pairs a recommendation-native reusable user encoder with a lightweight candidate decoder~\cite{chen2026rest}, SequenceO1 extends end-to-end modeling to ultra-long histories with sketch attention and low-rank caching~\cite{guan2026sequenceo1}, and VISTA decouples ultra-long target attention into cached user-history summary tokens and lightweight downstream candidate attention~\cite{chen2026vista}. Despite advancing Sequence Scaling, these sequence encoders evolve largely independently of dense feature interaction backbones, restricting fine-grained cross-modal fusion to late stages.

\subsection{Unified Feature Interaction and Sequence Modeling}
\label{sec:related-unified}

To overcome the late-fusion bottleneck, recent studies model non-sequential fields and behavior sequences jointly within a single backbone. One line of work, represented by MTGR, OneTrans, and TokenFormer~\cite{han2025mtgr,zhang2025onetrans,zhou2026tokenformer}, concatenates heterogeneous fields, behavior tokens, and target features into a unified self-attention stream, using mixed parameterization or layered attention patterns to handle token heterogeneity. However, studies such as TokenMixer-Large and UniMixer show that processing strongly heterogeneous tokens within a single self-attention stream remains suboptimal~\cite{jiang2026tokenmixerlarge,ha2026unimixer}. Another line, including MixFormer, HyFormer, and HELIX~\cite{huang2026mixformer,huang2026hyformer,zheng2026helix}, jointly scales dense capacity and sequence modeling, yet applies a uniform reading and interaction scheme across behavior domains without adapting to domain-specific sparsity, noise levels, and dependency ranges, while HELIX further restricts information flow to a unidirectional path for serving efficiency. A third group, including WHALE, InterFormer, and Kunlun~\cite{cai2026whale,zeng2024interformer,hou2026kunlun}, organizes sequence reading and feature interaction layer by layer or in an interleaved fashion. In particular, InterFormer and Kunlun couple non-sequential features with the full raw sequences in both directions, so that candidate information is written back into user-side sequence states. This makes those states candidate-dependent and rules out reuse across candidates, while interacting over the full history at every layer raises FLOPs and lets behavioral noise flow into the interaction, making it difficult to balance computational efficiency with bidirectional information flow in industrial ranking.

\subsection{Infra \& Model Co-Design}
\label{sec:related-codesign}

Scaling industrial ranking models under strict latency and cost budgets also depends heavily on system optimization and tight alignment between model design and execution. On the sparse training and compilation side, RecShard and AutoShard optimize embedding table sharding and device placement~\cite{sethi2022recshard,zha2022autoshard}, RECom and RecFlex build domain-specific compilers for heterogeneous embedding graphs and inference schedules~\cite{pan2024recom,pan2024recflex}, and FusedRec and TorchRec accelerate distributed embedding lookup and communication~\cite{huang2026fusedrec,ivchenko2022torchrec}. On the co-design side, Compute Only Once introduces UG-Separation to share user-side computation across candidates~\cite{lu2026computeonce}, LLaTTE studies multi-stage Sequence Scaling and offloads heavy user modeling to an asynchronous upstream stage~\cite{xiong2026llatte}, and ULTRA-HSTU co-designs input sequences, sparse attention, model topology, and execution kernels~\cite{ding2026ultrahstu}. Yet these efforts generally target isolated sparse subgraphs, asynchronous stages, or specific sequential architectures, and rarely align end-to-end training and serving execution with a unified heterogeneous ranking backbone.

\section{RecFormer}
\label{sec:method}

\subsection{Overall Architecture}
\label{sec:arch}

\begin{figure*}[t]
  \centering
  \includegraphics[width=\textwidth]{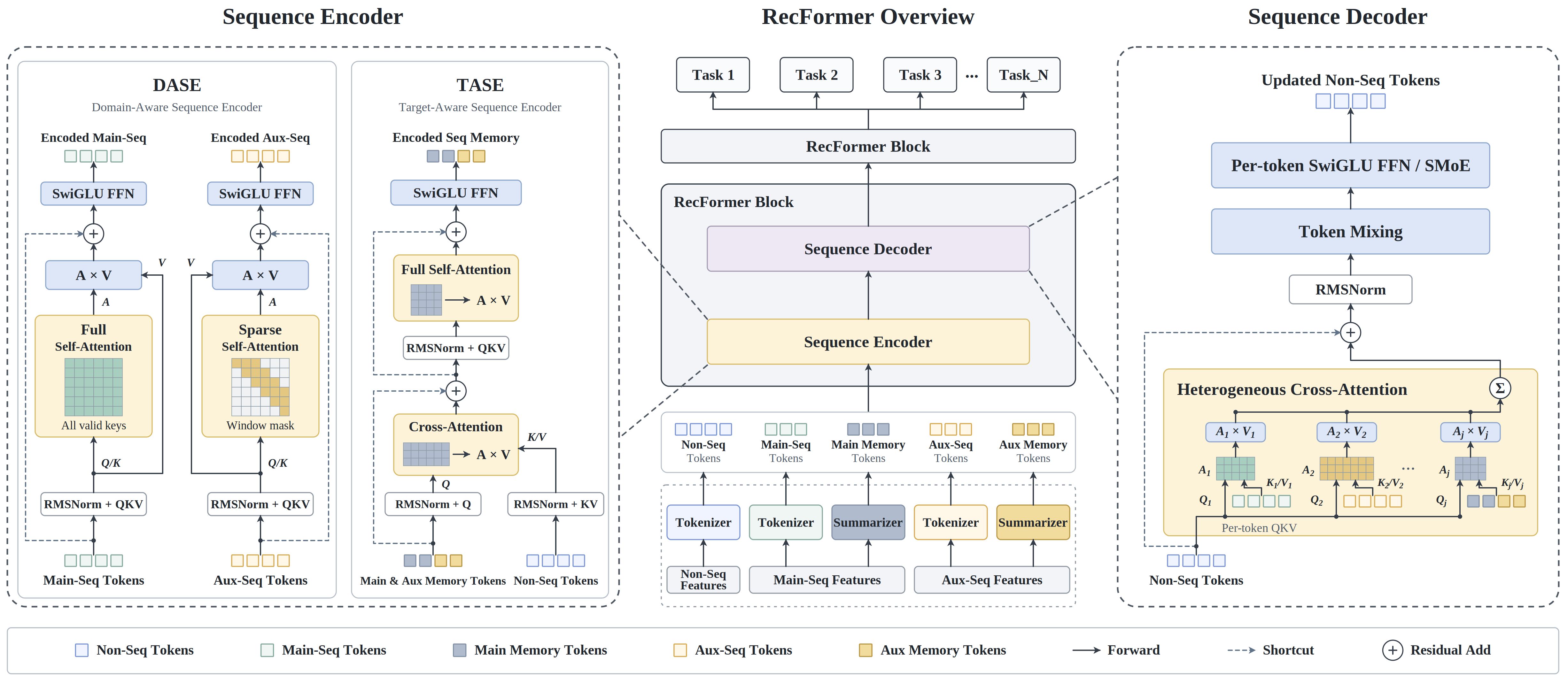}
  \caption{Overall architecture of RecFormer. Left: the inputs are tokenized into Non-Seq, Seq, and Seq Memory Tokens. Right: each RecFormer Block consists of the (a) Domain-Aware Sequence Encoder (DASE), which encodes the raw sequence of each behavior domain independently of the candidate; the (b) Target-Aware Sequence Encoder (TASE), which updates the Seq Memory Tokens together with the Non-Seq Tokens and enables cross-sequence interaction; and the (c) Sequence Decoder, which reads the sequence and memory representations into the Non-Seq Tokens for feature interaction. Arrows denote the direction of information flow.}
  \label{fig:overview}
\end{figure*}

Figure~\ref{fig:overview} presents the overall framework of RecFormer. On the input side, the non-sequential fields $X_{u,i}$ (for user $u$ and candidate item $i$) and the $R$ historical behavior sequences $\{S_r\}_{r=1}^{R}$ are mapped to Non-Seq Tokens and Seq Tokens by the Non-Seq Tokenizer and the Seq Tokenizer, respectively; in addition, conditioned on candidate-item information, the model aggregates the behavior sequences segment by segment into a Personalized Memory Summary Sequence, which is much shorter than the raw sequences and carries the behavioral evidence relevant to the current candidate.

The backbone consists of $L$ stacked RecFormer blocks. Within each block, DASE encodes the raw sequences independently within each behavior domain, applying full attention to the primary-domain (ad) sequences and sparse attention to the auxiliary-domain (non-ad) sequences, without using candidate information so that the computation can be shared across candidates; TASE operates on the much shorter memory summary sequence, which reads the Non-Seq Tokens to obtain user, candidate, and context information and then models dependencies within itself, so that the target and the sequences interact in a unified way; Sequence Decoder lets the Non-Seq Tokens read the raw sequences and the memory summary sequence and then perform feature interaction. The Non-Seq Tokens $N^{(L)}$ of the last layer are fed to the prediction heads. The concrete form of each module is given in Section~\ref{sec:block}.

\subsection{Tokenizers}
\label{sec:tokenizer}

How heterogeneous inputs are tokenized directly affects the efficiency and scalability of downstream feature interaction~\cite{chen2026rankup}. To map non-sequential fields and multi-domain behavior sequences into a shared token space, we design a Non-Seq Tokenizer and a Seq Tokenizer.

\subsubsection{Non-Seq Tokenizer}
\label{sec:Non-Seq-tokenizer}

The Non-Seq Tokenizer applies two parallel paths: a Group-wise path and an Auto-Split path. The Group-wise path constructs structured basic tokens according to feature importance; the Auto-Split path jointly reads all fields and embedding dimensions to produce token increments that enhance the basic representation, supplementing learnable cross-field combinations.

\paragraph{\textbf{Value-aware Group-wise Tokenizer.}}
The importance of different fields to the ranking target varies significantly. If all fields use the same embedding dimension, more important fields cannot obtain a representation space that matches their importance. The Non-Seq Tokenizer partitions the fields into several tiers $\mathcal{P}$ according to feature importance, and assigns a larger embedding dimension $d_p$ to more important tiers. Within each tier $p \in \mathcal{P}$, the fields are further divided into $n_p$ feature groups, and the set of fields in the $m$-th group is denoted $\mathcal{F}_{p,m}$. For each feature group, the embeddings $e_f \in \mathbb{R}^{d_p}$ of the fields in the group are first concatenated and then mapped to a token of unified dimension $d$ through a group-specific MLP:
\begin{equation}\label{eq:group-token}
t_{p,m}^{\mathrm{base}} = \operatorname{MLP}_{p,m}\!\left(\operatorname{Concat}_{f \in \mathcal{F}_{p,m}} e_f\right) \in \mathbb{R}^{d}.
\end{equation}
The tokens of all feature groups are concatenated in order to obtain the basic tokens $T^{\mathrm{base}} \in \mathbb{R}^{n \times d}$, where $n = \sum_{p \in \mathcal{P}} n_p$ is the total number of feature groups.

\paragraph{\textbf{Auto-Split Residual Enhancement.}}
Fixed grouping captures only intra-group relations and misses cross-group combinations. RecFormer pairs this base path with Auto-Split~\cite{jiang2026tokenmixerlarge}, which concatenates the embeddings of all fields into a vector $x$ so that each output token can jointly read all fields and embedding dimensions. The output is taken as a token increment and written back to the basic tokens through a zero-initialized per-token scaling coefficient $\boldsymbol{\alpha}$, as
\begin{equation}\label{eq:auto-split}
N^{(0)} = T^{\mathrm{base}} + \boldsymbol{\alpha} \odot \operatorname{Reshape}\left(\operatorname{MLP}(x),\, n,\, d\right), \qquad \boldsymbol{\alpha}_0 = \mathbf{0}.
\end{equation}
Initializing $\boldsymbol{\alpha}$ to zero zeroes out this residual branch at the beginning of training so that the tokenizer reduces to the Group-wise base path $T^{\mathrm{base}}$, and the cross-field increment is introduced gradually during training. Therefore, Auto-Split complements learnable combinations across fields and embedding dimensions while preserving the Group-wise base path.

\subsubsection{Seq Tokenizer}
\label{sec:seq-tokenizer}

The Seq Tokenizer maps the multiple features of each behavior to a representation of unified dimension. For a behavior $b_{r,l}$ in the sequence $S_r = (b_{r,1}, \ldots, b_{r,L_r})$ of the $r$-th behavior domain, arranged in reverse chronological order so that $b_{r,1}$ is the most recent, the embeddings of its multiple features are concatenated and projected to yield $\bar{s}_{r,l}$:
\begin{equation}\label{eq:seq-token}
\bar{s}_{r,l} = \operatorname{Proj}_r\left(b_{r,l}\right).
\end{equation}
Encoding each behavior independently misses local sequence context. RecFormer applies the mixing-and-reverting operator from TokenMixer-Large~\cite{jiang2026tokenmixerlarge} and mixes the $2h+1$ behavior representations inside the neighborhood window $[l-h,\, l+h]$ of position $l$ to obtain a representation that incorporates local context:
\begin{equation}\label{eq:local-mixing}
\tilde{s}_{r,l} = \operatorname{LocalMix}\left(\bar{s}_{r,l-h}, \ldots, \bar{s}_{r,l+h}\right).
\end{equation}
$\operatorname{LocalMix}$ first mixes the behavior representations in the window along the token dimension and then reverts them to the representation of a single position, and its parameters do not grow with the sequence length. The mixed result is written back to the original representation through a gated residual:
\begin{equation}\label{eq:local-gate}
s_{r,l}^{(0)} = \bar{s}_{r,l} + \gamma_{r,l}\left(\tilde{s}_{r,l} - \bar{s}_{r,l}\right), \qquad
\gamma_{r,l} = \sigma\left(W_g\left[\bar{s}_{r,l}; \tilde{s}_{r,l}\right]\right),
\end{equation}
where $\sigma$ is the Sigmoid function, $W_g$ is a learnable projection of the gate, and $\gamma_{r,l}$ controls how strongly the local context is written back.

\paragraph{\textbf{Memory Sequence Aggregation.}}
To read long behavior histories at an affordable cost while remaining aware of the target, RecFormer compresses the Seq Tokens into a short memory summary sequence before the first block: conditioned on the candidate item, it aggregates each segment of the sequence into one Memory Token, balancing efficiency and effectiveness. Let $q_{u,i} = \operatorname{Proj}_q(X_{u,i})$ be a target query derived from the candidate-item-related fields. The sequence of the $r$-th behavior domain is partitioned by position into $J_r$ non-overlapping segments $\{\mathcal{I}_{r,j}\}_{j=1}^{J_r}$. Since recent behaviors are more informative for the current request, the segments are shorter toward the recent end, so that recent behaviors are preserved at a finer granularity. For each segment, $q_{u,i}$ is used as the Query to compute attention weights over the Seq Tokens $s_{r,l}^{(0)}$ (Eq.~\eqref{eq:local-gate}) within the segment, which are then weighted and summed to yield one Memory Token:
\begin{equation}\label{eq:memory-token}
m_{r,j}^{(0)} = \sum_{l \in \mathcal{I}_{r,j}} \alpha_{r,l}\, s_{r,l}^{(0)}, \qquad
\alpha_{r,l} = \operatorname*{Softmax}_{l \in \mathcal{I}_{r,j}}\left(\frac{\left(W_Q q_{u,i}\right)^{\top}\left(W_K s_{r,l}^{(0)}\right)}{\sqrt{d}}\right),
\end{equation}
where $W_Q$ and $W_K$ are learnable projections and $\alpha_{r,l}$ is the attention weight of each behavior in the segment with respect to the current candidate. The Seq Memory Tokens of all segments are concatenated in order to obtain the memory summary sequence $M^{(0)} = \operatorname{Concat}_{r,j}\left(m_{r,j}^{(0)}\right)$, whose length $\sum_r J_r$ is much smaller than the total raw length $\sum_r L_r$. Each Memory Token inherits the position and the timestamp of the most recent behavior in its segment.

\subsection{RecFormer Block}
\label{sec:block}

Each RecFormer Block takes as input the Non-Seq states, the behavior-domain sequence states, and the memory summary states. Within the block, DASE encodes each raw sequence inside its own behavior domain, the TASE lets the memory summaries read the Non-Seq states and builds dependencies among them, and the Sequence Decoder reads both the raw sequences and the memory summaries and then performs feature interaction. Only the memory sequence aggregation, TASE, and Sequence Decoder depend on the candidate, so the output of DASE can be reused across the multiple candidates of the same request.

\subsubsection{Domain-Aware Sequence Encoder (DASE)}
\label{sec:dase}

DASE models contextual dependencies within each behavior domain to produce sequence representations for the subsequent readout. A user's long behavior history consists of multiple sequences, each drawn from a different domain. These include sequences of ad interactions from the advertising domain and sequences of non-ad behaviors, such as content consumption, from other domains. Because ad interactions are relatively sparse, behaviors from other domains provide auxiliary signals. These domains differ in behavior density, noise level, and effective dependency range, so a unified attention range can hardly balance modeling capability and computational efficiency. Therefore, DASE configures each behavior domain with an attention range that matches its own characteristics: primary-domain behaviors are relatively sparse, less noisy, and directly related to the ranking target, and thus use full attention to preserve long-range dependencies across positions; auxiliary-domain behaviors are denser, the sequences are longer, and weakly relevant information is more abundant, and thus use sparse attention to suppress distant noise while reducing computation.

Concretely, the visible range of each behavior domain is specified by the attention mask
\begin{equation}\label{eq:dase-mask}
\mathcal{M}_{ij}^{(r)} =
\begin{cases}
0, & r \in \mathcal{R}_{\mathrm{pri}},\\
0, & r \in \mathcal{R}_{\mathrm{aux}} \ \text{and} \ j \in \mathcal{N}_r(i),\\
-\infty, & \text{otherwise},
\end{cases}
\end{equation}
where $\mathcal{R}$ is the set of all behavior domains, $\mathcal{R}_{\mathrm{pri}} \subset \mathcal{R}$ and $\mathcal{R}_{\mathrm{aux}} \subset \mathcal{R}$ contain the primary-domain and auxiliary-domain behavior domains, respectively, and $\mathcal{N}_r(i)$ is the set of positions visible to position $i$ in the auxiliary-domain sequence $r$, given by a sliding window over the $W$ most recent behaviors preceding $i$ within the same domain, together with $i$ itself.

\begin{figure}[h]
  \centering
  \includegraphics[width=0.98\columnwidth]{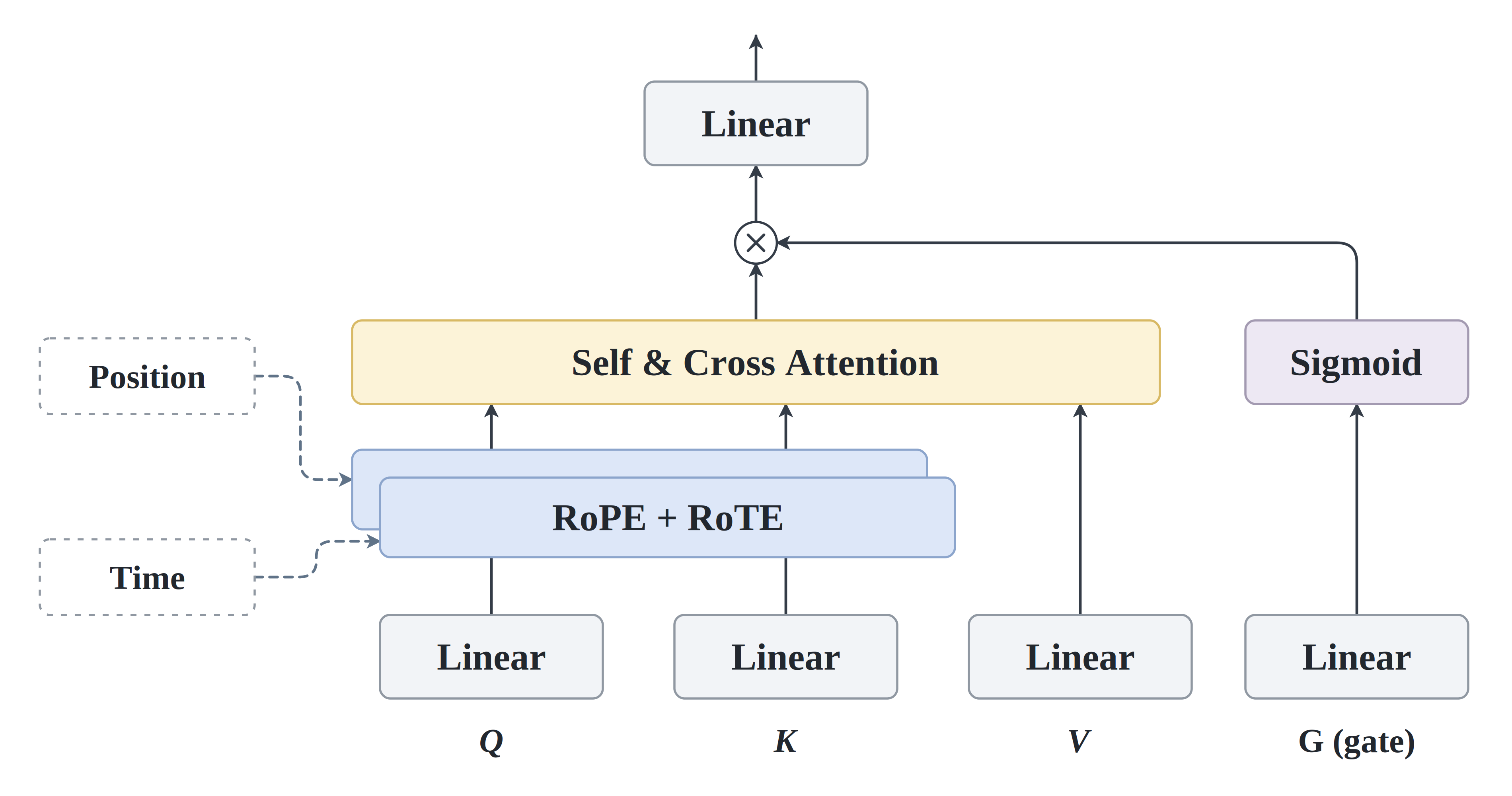}
  \caption{Gated attention with rotary position and time embeddings. Queries and keys are rotated by the ordinal position (RoPE) or by their timestamps (RoTE), with a head-specific granularity.}
  \label{fig:gated-attn}
\end{figure}

Because behaviors occur at irregular times, ordinal position alone cannot reflect how recent a behavior is. Following RoPE~\cite{su2024roformer} and the Rotary Temporal Embedding (RoTE) of ReST~\cite{chen2026rest}, DASE rotates the queries and keys, which are projected independently for each behavior domain, before computing attention scores (Figure~\ref{fig:gated-attn}). The attention heads are divided into two groups: one group uses RoPE, whose rotation index is the ordinal position, and the other uses RoTE, whose rotation index is a timestamp discretized at a head-specific granularity such as one second, one minute, one hour, or one day: within a behavior domain both the query and the key of a behavior are rotated by the timestamp of that behavior, which is fixed once the behavior is logged, so that the two indices differ by the elapsed time between the two behaviors. Let $q_a(x)$ and $k_a(x)$ denote the query and the key of token $x$ in head $a$, and $\pi_a(x)$ its rotation index; the rotated query and key are then
\begin{equation}\label{eq:rote}
\tilde{z}_a(x) = \operatorname{Rot}_{\Theta}\!\big(\pi_a(x)\big)\, z_a(x), \qquad z \in \{q, k\},
\end{equation}
where $\operatorname{Rot}_{\Theta}(\cdot)$ is the block-diagonal rotary matrix.

In addition, DASE introduces Gated Attention~\cite{qiu2025gatedattention}, which applies a sigmoid gate computed from the current sequence state to the aggregated context before the output projection, so as to suppress irrelevant or noisy context. Combining the domain mask, rotary embeddings, and gated attention, block $t$ updates each behavior-domain sequence as $S_r^{(t+1)} = \operatorname{DASE}_r(S_r^{(t)}; \mathcal{M}^{(r)})$.

\subsubsection{Target-Aware Sequence Encoder (TASE)}
\label{sec:tase}

Whether a behavior sequence is aware of the target is critical for ranking, but letting the full raw sequence perceive the candidate directly is not only computationally expensive, it also makes the sequence states candidate-dependent, so they can no longer be shared across candidates. RecFormer therefore lets the compressed memory summary sequence perceive the target instead: its length is much smaller than that of the raw sequence, which reduces the cost significantly, while the encoding of the raw sequences by DASE remains candidate-independent. Moreover, the memory summary sequence enables cross-sequence interaction while avoiding the excessive noise of interacting directly among the raw sequences.

However, the memory summary sequence obtained at the aggregation stage is built solely from the query derived from the candidate fields: each Memory Token summarizes only its own segment, without incorporating user and context features or exchanging information across tokens. TASE therefore further updates the memory summary sequence inside each block. It consists of Gated Cross-Attention (GCA), Gated Self-Attention (GSA), and a feed-forward network, where GCA and GSA both follow the gated attention of Section~\ref{sec:dase}. In addition, GSA rotates the queries and keys of the Seq Memory Tokens in the same way as DASE.

First, GCA takes the Seq Memory Tokens as the Query and reads the Non-Seq Tokens $N^{(t)}$ to aggregate the user, candidate, and context information into the Seq Memory Tokens, so that the summaries, which so far reflect only the candidate query, are further combined with user and context information:
\begin{equation}\label{eq:mem-ns}
\widetilde{M}_r^{(t)} = M_r^{(t)} + \operatorname{GCA}_r\!\left(M_r^{(t)}; N^{(t)}\right).
\end{equation}
Second, GSA applies self-attention jointly over the Seq Memory Tokens of all behavior domains: each domain $r$ uses its own Q/K/V, gate, and output projections on $\widetilde{M}_r^{(t)}$, while its queries attend over the concatenated keys and values of all domains under a unified softmax, building dependencies across segments and behavior domains:
\begin{equation}\label{eq:mem-self}
\widehat{M}_r^{(t)} = \widetilde{M}_r^{(t)} + \operatorname{GSA}_r\!\left(\widetilde{M}_r^{(t)};\, \widetilde{M}_1^{(t)}, \ldots, \widetilde{M}_R^{(t)}\right).
\end{equation}
Finally, a feed-forward network applies a non-linear transformation to each Memory Token to further fuse the above information:
\begin{equation}\label{eq:mem-ffn}
M_r^{(t+1)} = \widehat{M}_r^{(t)} + \operatorname{FFN}_r\!\left(\operatorname{Norm}\!\left(\widehat{M}_r^{(t)}\right)\right),
\end{equation}
where $\operatorname{FFN}_r$ is a feed-forward network that is independent across behavior domains and shares parameters across tokens, and $\operatorname{Norm}$ is a normalization layer. The parameters of all the above steps are configured independently per behavior domain.

\subsubsection{Sequence Decoder}
\label{sec:Sequence Decoder}

Sequence Decoder first reads the sequences and then performs feature interaction. Since the Non-Seq Tokens correspond to heterogeneous fields such as user, candidate, and context, their demands on the sequences differ. To reflect the heterogeneity of the fields, MixFormer~\cite{huang2026mixformer} adopts a token-as-head readout, which assigns a single attention head to each token, but the attention dimension of each token is then restricted to the head dimension. RecFormer therefore adopts Heterogeneous Cross Attention (HCA), in which the Non-Seq Tokens act as the Query and read the raw sequence state of each behavior domain and the memory summary sequence, and each token uses its own Query, Gate, and Output projections (Per-Token QGO) for every readout path while retaining the multi-head readout, so that the attention dimension of each token is several times that of MixFormer. HCA thus enlarges the readout subspace available to each token while preserving field heterogeneity, at the cost of a modest increase in parameters:
\begin{multline}\label{eq:ns-readout}
\widetilde{N}^{(t)} = N^{(t)} + \sum_{r=1}^{R} \operatorname{HCA}_{r}\!\left(N^{(t)}; S_r^{(t+1)}\right) \\
+ \operatorname{HCA}_{M}\!\left(N^{(t)}; M_1^{(t+1)}, \ldots, M_R^{(t+1)}\right).
\end{multline}
Following Figure~\ref{fig:gated-attn}, since Non-Seq Tokens carry no sequence position and no timestamp of their own, sharing instead the timestamp of the request, the positional heads of HCA rotate only the key side by the ordinal position and leave the Non-Seq queries unrotated, whereas in the RoTE heads each sequence or memory key is rotated by its own behavior timestamp and each Non-Seq query is rotated by the request time. The key rotation therefore does not involve the request time, and the two indices differ by the lag of the behavior to the request.

In the feature-interaction step, the Non-Seq state passes through token mixing and a per-token sparse mixture-of-experts network (PerToken-SMoE) in sequence~\cite{zhu2025rankmixer,jiang2026tokenmixerlarge}:
\begin{align}
\bar{N}^{(t)} &= \operatorname{Norm}\!\left(\widetilde{N}^{(t)} + \operatorname{TokenMixing}\!\left(\operatorname{Norm}\!\left(\widetilde{N}^{(t)}\right)\right)\right), \label{eq:ns-mix}\\
N^{(t+1)} &= \operatorname{Norm}\!\left(\bar{N}^{(t)} + \operatorname{PTSMoE}\!\left(\bar{N}^{(t)}\right)\right), \label{eq:ns-smoe}
\end{align}
where $\operatorname{TokenMixing}$ is a parameter-free operator that mixes information along the token dimension while keeping the number of tokens unchanged, and $\operatorname{PTSMoE}$ applies an independent SMoE to each token. Each SMoE consists of shared experts and routed experts: the shared experts always participate in the computation and extract general interest representations, while the routed experts are dynamically selected per token as Top-$k$ to model personalized information. The routing stage adopts a loss-free load-balancing strategy~\cite{wang2024lossfreemoe}, which maintains for each routed expert a dynamic bias that only participates in expert selection, so that no additional balancing loss is needed.

\subsection{Teacher Scaling and Multi-channel Distillation}
\label{sec:distillation}

\begin{figure*}[t]
  \centering
  \includegraphics[width=1.0\textwidth]{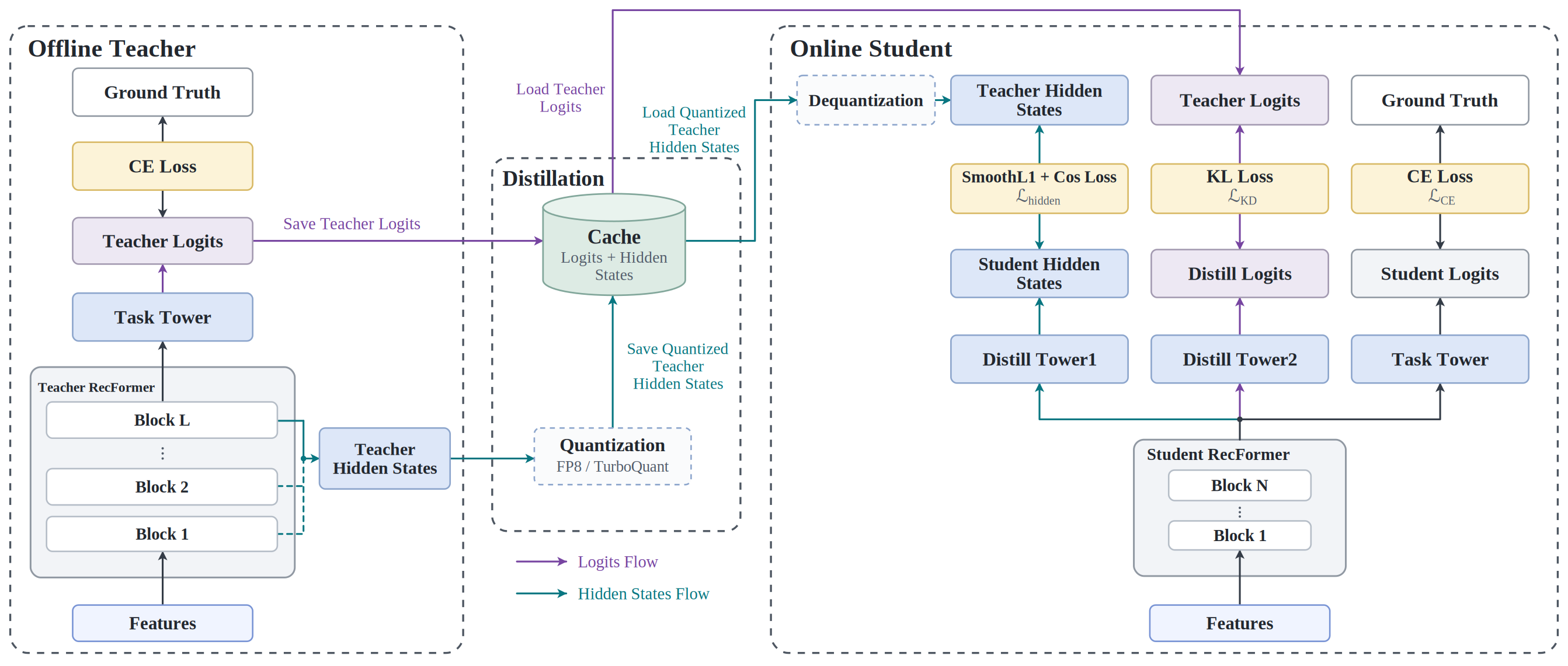}
  \caption{Multi-channel Distillation. Teacher logits and mean-pooled hidden states are cached and loaded by the student, which trains the main-task, logit, and hidden-state channels in parallel.}
  \label{fig:distill}
\end{figure*}

Scaling up the dense parameters of RecFormer yields consistent accuracy gains, but the online serving budget prevents us from scaling up the online model itself. We therefore adopt knowledge distillation: a large teacher, scaled up in width, depth, and sequence length, is trained offline, and a lightweight student that fits the serving budget is trained to inherit its capability. However, logit distillation, e.g., RecDistill~\cite{ding2026recdistill}, transfers the teacher's soft labels to the student as supervision. Soft labels smooth the training target, yet they convey only final predictions and carry little of the intermediate representations the teacher forms over behavior histories, item semantics, and higher-order feature interactions. The student therefore inherits only part of the teacher's gain, which caps the knowledge transfer ratio.

Inspired by~\cite{zheng2026loopfm}, RecFormer adopts multi-channel distillation to widen the information channel from the teacher to the student. The student is trained through three channels: (i) a main-task channel, supervised by ground-truth labels; (ii) a logit channel, which matches the teacher's soft labels through a distill tower; and (iii) a hidden-state channel, which aligns the student's hidden states with the teacher's cached hidden state through a hidden head, transferring the intermediate knowledge that soft labels cannot convey.
As shown in Figure~\ref{fig:distill}, the teacher is run once over the training data and its logits and mean-pooled hidden state are written to a cache; the student then reads these cached targets and optimizes the three channels in parallel. In our main setup, we cache the mean-pooled hidden state of the final teacher block (while the pipeline also supports optional intermediate-block states) and optionally store it in quantized form (e.g., FP8 or TurboQuant) to reduce cache storage and I/O overhead.
Logit distillation lets the student mimic the teacher's predictions, whereas hidden-state alignment lets the student learn the higher-order interaction information between the user and the behavior sequence that the teacher encodes.
The three channels are optimized jointly,
\begin{equation}\label{eq:distill-loss}
\mathcal{L}_{\mathrm{total}} = \mathcal{L}_{\mathrm{CE}} + \lambda_{\mathrm{KD}}\,\mathcal{L}_{\mathrm{KD}} + \lambda_{\mathrm{hidden}}\,\mathcal{L}_{\mathrm{hidden}},
\end{equation}
where $\mathcal{L}_{\mathrm{CE}}$ is the cross-entropy loss of the main task, $\mathcal{L}_{\mathrm{KD}}$ is the soft-label distillation loss, $\mathcal{L}_{\mathrm{hidden}}$ aligns the student hidden states with the teacher hidden state, and $\lambda_{\mathrm{KD}}$ and $\lambda_{\mathrm{hidden}}$ weight the two distillation channels. Appendix~\ref{app:distill} provides the detailed formulations of $\mathcal{L}_{\mathrm{KD}}$ and $\mathcal{L}_{\mathrm{hidden}}$. Since the teacher is frozen during distillation, its logits and hidden states are computed once and cached, so student training requires no teacher forward pass. At serving time, the distillation channels are discarded and only the main-task channel is kept, so the gains from distillation come at no additional online cost.
\section{Infra \& Model Co-Design for Training and Inference}
\label{sec:system}

\begin{figure*}[t]
  \centering
  \includegraphics[width=0.9\textwidth]{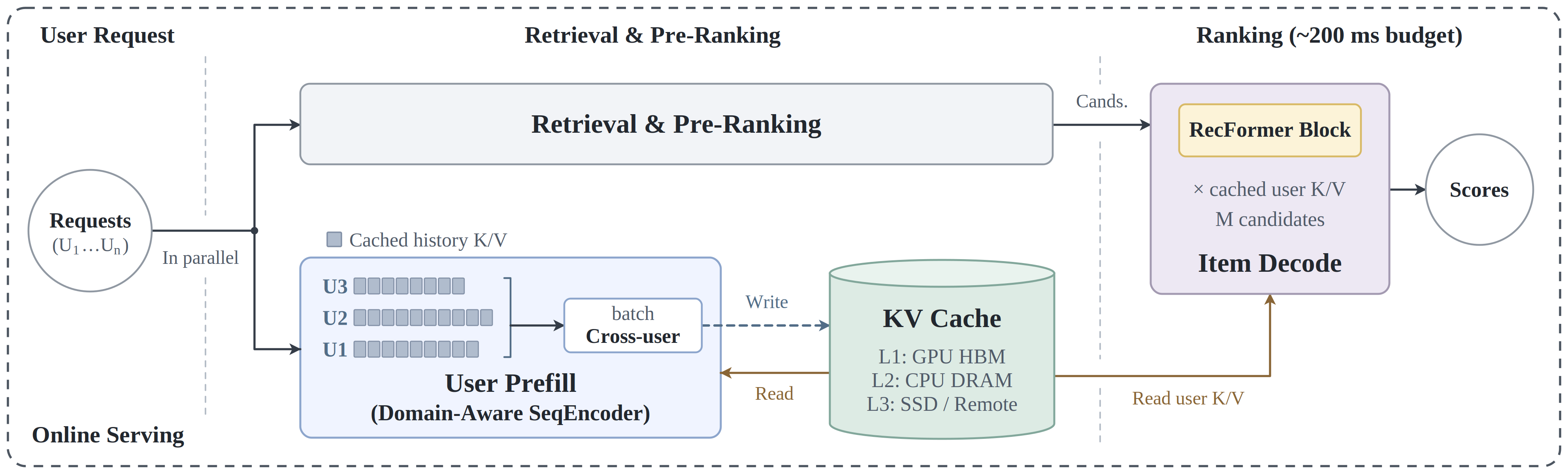}
  \caption{User-shared precomputation. The User-side computation is moved forward to the retrieval stage, and the Item side reuses the cached keys/values for all candidates of the request.}
  \label{fig:user-precompute}
\end{figure*}

Industrial training focuses on throughput and cost, while online serving must meet strict latency and throughput budgets. RecFormer aligns its model topology with the execution graph at design time so that training and inference share one execution path and benefit from the same core optimizations. We describe the training and inference optimizations below, with implementation details in Appendix~\ref{app:system}.

\subsection{Training-Side Optimization}
\label{sec:training-opt}

The training throughput of long-sequence recommendation models is constrained by three kinds of overhead: wasted computation and memory caused by variable-length sequences, a large number of fine-grained operators produced by heterogeneous attention and mixture-of-experts structures, and the per-table computation and collective communication of hundred-billion-scale sparse parameters. RecFormer optimizes each of these overheads as follows.

\subsubsection{End-to-End Ragged Operators}
\label{sec:ragged}

Behavior sequences in industrial recommendation are highly sparse and skewed in length, and padding them to the maximum length in a batch wastes a large amount of computation and memory on the few longest sequences. RecFormer uses end-to-end ragged operators, representing the whole batch with a compactly packed valid-token tensor and an offset array, and the ragged representation runs through side-information fusion, QKV/FFN projections, and attention, so that every operator directly consumes and produces packed states without repeated padding and unpadding between layers. As a result, the computation of projection, FFN, and attention scales with the number of valid tokens rather than with the maximum length. Compared with fixed-length computation, ragged variable-length operators are more likely to cause imbalanced GPU load; we therefore adopt Persistent CTA scheduling, where a fixed pool of CTAs continuously fetches tasks from a global task queue and dynamic task stealing smooths the long tail. In our industrial advertising scenario, compared with fixed-length computation, end-to-end ragged operators cut both the memory footprint and the computation FLOPs by more than 80\%.

\subsubsection{Structured Masked FlashAttention}
\label{sec:masked-fa}

The RecFormer structure introduces several kinds of masked attention computation, which standard FlashAttention-4~\cite{zadouri2026flashattention4} cannot support efficiently under arbitrary masks. We therefore implement Masked FlashAttention-4, which decomposes an arbitrary global mask into four local tile types (SKIP, FULL, upper-triangular, and lower-triangular). All sparse patterns share one execution path, and masked-out tiles are skipped during plan generation. Specifically, the tokens in DASE are partitioned into segments by sample and behavior domain, and a segment-level type matrix describes the relation between segments, so that sample isolation, masking between behavior domains, and full or windowed visibility within a domain are uniformly expressed. Based on the segment structure, the kernel directly generates the forward and backward execution plans without scanning the complete tile grid, and SKIP tiles do not enter the plan, neither loading K/V nor computing $QK^\top$, Softmax, and the weighted sum over $V$.

\subsubsection{Agentic Kernel Fusion}
\label{sec:kernel-fusion}

RecFormer contains a large number of fine-grained operators, and executing them operator by operator brings considerable intermediate tensor traffic and kernel launch overhead. We apply Agentic Kernel Fusion to organize operator fusion into a closed loop of five steps and run it on the real training procedure through two nested loops (Appendix~\ref{app:kernel-fusion}). The fusion is applied to the DASE attention prologue and epilogue as well as to the expert routing and per-token mixture-of-experts feed-forward in the Sequence Decoder, reducing the number of kernels from 83 to 13, a reduction of about 84.3\%, and improving both training and inference throughput by more than 30\% over a \texttt{torch.compile} + manual fusion baseline. Since the two paths share the same fused implementation, the serving-side gain comes without separate cost.

\subsubsection{Sparse Compilation Optimization}
\label{sec:sparse-compile}

The sparse embedding parameters of recommendation models reach the hundred-billion scale, yet the sparse path is usually a black-box node in the computation graph, so cross-table and cross-stage opportunities are hard to exploit by existing parameter sharding methods, domain compilers, and fused embedding systems~\cite{sethi2022recshard,zha2022autoshard,pan2024recom,pan2024recflex,huang2026fusedrec}, which each handle only storage mapping, inference graphs, or tables with consistent configurations. We therefore adopt the SparseLift sparse compiler~\cite{sparselift2026}: it recovers sparse semantics from the model, estimates the benefit of each strategy with an incremental cost model relative to the current plan, and lets a constraint-aware planner organize the selected strategies into four kinds of transformations: communication aggregation, subgraph parallelization, code generation, and latency hiding (Appendix~\ref{app:sparse-compile}). The resulting plan is generated at initialization and reused throughout steady-state training. On an industrial training task, SparseLift improves steady-state training throughput by 16.5\% and 6.9\% over the native baseline and manual sparse tuning, respectively; on the public DLRM benchmark, it achieves 1.60$\times$ and 1.26$\times$ model execution speedup over DLRM-Baseline and TorchRec~\cite{ivchenko2022torchrec}, respectively.

\subsection{Inference-Side Optimization}
\label{sec:inference-opt}

Online serving faces more stringent constraints: the end-to-end latency of an advertising recommendation request is usually several hundred milliseconds, and the budget left for a single module such as fine ranking is even tighter, while the system serves tens of billions of requests per day. Meanwhile, multiple candidates in the same request repeatedly compute the same user states and repeatedly transfer identical sparse features, and per-request latency is highly sensitive to kernel launch and synchronization. We optimize inference along three dimensions: state reuse, computation, and communication.

\subsubsection{User-Shared Precomputation}
\label{sec:user-precompute}

A request usually contains a single user and several hundred candidate ads, which leaves room for optimizing the shared user computation. RecFormer splits the inference graph into a candidate-independent User side and a candidate-dependent Item side, and all candidates of the same request can share the User-side computation (e.g., the sequence states output by DASE and their keys/values, i.e., the KV cache), so that the User-side cost does not grow with the number of candidates.

Inspired by the separation of prefill and decode in large language models~\cite{zhong2024distserve,patel2024splitwise}, RecFormer detaches the User-side computation and moves it forward to the retrieval stage (Figure~\ref{fig:user-precompute}), so that the ranking stage directly consumes the precomputed keys/values and compact states, which releases more latency budget for ranking under a fixed latency limit. With the extra latency headroom, the requests of multiple users within a short time window can further be merged into one cross-user batch (the batch size can be increased to more than 3$\times$ that of batching in ranking), so that a single parameter read serves multiple Users and Items in parallel and the memory-access bottleneck is alleviated. Precomputation and batch grouping together bring more than 50\% performance improvement for models with hundred-GFLOPs scale.

As the computation keeps growing, the KV cache can further be moved offline across tiered storage (GPU HBM, CPU DRAM, and remote cache), where the results are stored keyed by the user identifier, the model version, and the behavior sequence version, so that they can be reused not only across the $M$ candidates of a request but also across requests of the same user. Because the rotated keys carry only the behavior timestamps, they do not depend on the request time and are computed once, whereas the queries are rotated at readout with the current request time. When the model version changes, the cache is invalidated and recomputed in full.

\subsubsection{Layer-aware Mixed-Precision Inference}
\label{sec:mixed-precision}

Different modules vary in numerical sensitivity and weight or activation distributions are uneven, so uniformly quantizing the entire model to FP8 risks accuracy degradation or numerical overflow. We apply a layer-aware mixed-precision strategy, configuring FP8 weights and activations for GEMM-intensive modules suitable for low-precision execution while preserving BF16 or FP32 for numerically sensitive modules, with per-channel scaling for weights and dynamic per-token scaling for activations to avoid numerical overflow. Preventing overflow with dynamic scaling avoids inserting extra normalization between the up- and down-projections of the SwiGLU FFN and enables wider kernel fusion. Aligning GEMM shapes to the target hardware further reduces padding waste and kernel launch overhead while better utilizing Tensor Cores. Experiments show that this scheme improves performance by more than 50\% over BF16 and 270\% over FP32.

\subsubsection{Indexed Value Broadcast}
\label{sec:ivb}

Long-sequence features greatly increase sparse embeddings. Within a serving batch, multiple candidates of the same user and high-frequency IDs share a large fraction of identical sparse feature keys, so transferring expanded per-sample embeddings wastes PCIe bandwidth and adds redundant memory access and latency. RecFormer adopts Indexed Value Broadcast: the sparse feature keys are deduplicated on the CPU side, only the unique feature values and a compact index are transferred to the GPU, and the GPU restores the per-sample layout by index scatter, keeping the feature order and input semantics unchanged. The transfer volume thus depends on the number of unique features rather than on the number of per-sample features. Experiments show that this reduces host-to-device (H2D) transfer volume by more than 75\% and lowers communication latency by more than 10\,ms.

\section{Experiments}
\label{sec:exp}

We evaluate RecFormer offline on two public benchmarks and an industrial advertising dataset and conduct online A/B tests in the industrial system. The experiments cover overall effectiveness and efficiency, key design choices, scaling behavior, teacher training and distillation, and online deployment effectiveness.

\subsection{Experimental Setup}
\label{sec:setup}

\paragraph{Datasets.}
We evaluate on two chronologically split public benchmarks, TaobaoAd~\cite{tianchi2018taobaoad} and TAAC-2025~\cite{pan2026taac}, together with a large-scale industrial advertising dataset. TaobaoAd contains 26.5M ad impressions across 1.14M users over 8 days with 16 Non-Seq fields, combining item histories with brand features truncated to 300 events. TAAC-2025 uses the TencentGR-10M benchmark of 10M user sequences with four side-information fields, truncated to 100 events. The industrial dataset is collected chronologically over roughly 2.5 years from a large-scale production advertising pCVR system and contains over 20 billion samples. Each sample contains more than 1{,}000 Non-Seq fields covering user, candidate ad, and request context, together with multi-domain behavior sequences of up to 12K events across primary ad domains and auxiliary domains such as content, whose length distribution, sparsity, and noise level differ significantly. Across all datasets, the sparse attention on the auxiliary domains uses a sliding window of $W=16$ behaviors.

\paragraph{\textbf{Baselines.}}
For the industrial dataset, we select LONGER + RankMixer, OneTrans, HyFormer, and MixFormer as comparison methods~\cite{zhu2025rankmixer,chai2025longer,zhang2025onetrans,huang2026hyformer,huang2026mixformer}. LONGER + RankMixer combines a feature interaction model with a long-sequence modeling model and represents the modular compositional solution; OneTrans, HyFormer, and MixFormer jointly perform feature interaction and sequence modeling within a unified backbone and represent unified modeling methods. All methods share the same training data, input features, prediction heads, and optimization and evaluation protocols. All models in the offline comparison are trained from scratch without teacher distillation, so the offline gains reflect the architecture and scaling of RecFormer alone; the effect of teacher training and distillation is studied separately in Section~\ref{sec:distill-exp}. On the public benchmarks, we compare against the same four baselines under matched dense parameter budgets, with all methods sharing the same Non-Seq and Seq Tokenizers so that the comparison isolates the differences in the backbone.

\paragraph{\textbf{Evaluation Metrics.}}
Offline experiments evaluate ranking quality with the Area Under the ROC Curve (AUC). We report absolute AUC on both public datasets. On the industrial dataset, the overall performance and ablation results are reported as the AUC change ($\Delta$AUC) relative to the respective base configuration. Efficiency is characterized by the number of non-embedding parameters and the forward FLOPs per sample. Online experiments report the relative lift of business metrics such as GMV in A/B tests with respect to the control group.

\subsection{Overall Performance}
\label{sec:overall}

\begin{table}[h]
  \caption{Performance comparison on the public datasets TaobaoAd and TAAC-2025.}
  \label{tab:public}
  \centering
  \footnotesize
  \setlength{\tabcolsep}{4pt}
  \begin{tabular}{@{}llrr@{}}
    \toprule
    Dataset & Model & Val AUC $\uparrow$ & Test AUC $\uparrow$ \\
    \midrule
    \multirow{5}{*}{TaobaoAd} 
    & LONGER + RankMixer & $\underline{0.6115\pm 0.0020}$ & $\underline{0.6025\pm 0.0016}$ \\
    & OneTrans & $0.6099\pm 0.0034$ & $0.5993\pm 0.0043$ \\
    & HyFormer & $0.6071\pm 0.0021$ & $0.5981\pm 0.0018$ \\
    & MixFormer & $0.6002\pm 0.0008$ & $0.5921\pm 0.0009$ \\
    & RecFormer & $\mathbf{0.6143\pm 0.0018}$ & $\mathbf{0.6051\pm 0.0021}$ \\
    \midrule
    \multirow{5}{*}{TAAC-2025} 
    & LONGER + RankMixer & $0.7775\pm 0.0003$ & $0.7685\pm 0.0002$ \\
    & OneTrans & $\underline{0.7779\pm 0.0004}$ & $\underline{0.7711\pm 0.0004}$ \\
    & HyFormer & $0.7773\pm 0.0008$ & $0.7694\pm 0.0012$ \\
    & MixFormer & $0.7776\pm 0.0008$ & $0.7695\pm 0.0009$ \\
    & RecFormer & $\mathbf{0.7819\pm 0.0002}$ & $\mathbf{0.7761\pm 0.0004}$ \\
    \bottomrule
  \end{tabular}
\end{table}

\begin{table}[h]
  \caption{Comparison of ranking quality and computational cost of the main models on the industrial dataset. RecFormer* is sized to match the 1.1B parameter budget of the baselines, so that its gain is measured at matched capacity.}
  \label{tab:main}
  \centering
  \footnotesize
  \setlength{\tabcolsep}{4pt}
  \begin{tabular}{@{}lccc@{}}
    \toprule
    Model & \#Params & FLOPs & $\Delta$AUC \\
    \midrule
    LONGER + RankMixer & 1.01B & 2.31G & -- \\
    OneTrans & 1.01B & 12.17G & +0.21pp \\
    HyFormer & 1.08B & 7.30G & +0.14pp \\
    MixFormer & 1.01B & 2.34G & +0.22pp \\
    RecFormer* & 1.10B & 7.50G & \textbf{+0.51pp} \\
    RecFormer & 1.23B & 9.02G & \textbf{+0.56pp} \\
    \bottomrule
  \end{tabular}
\end{table}

\paragraph{Results on Public Datasets.}
Table~\ref{tab:public} summarizes performance on TaobaoAd and TAAC-2025. On the public benchmarks, where histories are short and behaviors are simple and comparatively noise-free, late fusion already captures most of the interaction that matters, so the unified baselines bring little gain over LONGER + RankMixer. RecFormer still improves over both families under this regime and achieves the highest test AUC on both benchmarks, indicating that its gains are not confined to the long-history industrial setting.

\paragraph{Results on the Industrial Dataset.}
While the public benchmarks confirm the generality of RecFormer on shorter sequences, industrial advertising ranking involves multi-domain histories and billion-parameter backbones. Table~\ref{tab:main} compares the ranking quality and computational cost of all methods, with $\Delta$AUC measured against LONGER + RankMixer.

On the industrial dataset, all unified backbones outperform the modular baseline LONGER + RankMixer, confirming the value of coupling feature interaction with sequence modeling beyond late fusion. Comparing the unified baselines reveals that ranking gains do not follow raw compute or parameter count alone. MixFormer operates near the baseline cost yet achieves the strongest baseline gain, whereas OneTrans requires over five times the FLOPs and HyFormer uses the most parameters among the baselines while both deliver smaller improvements. RecFormer*, with compute comparable to HyFormer and well below OneTrans, already achieves +0.51pp, showing that its gain holds at matched capacity. Expanding to 1.23B brings it to +0.56pp, more than doubling the gain of every unified baseline. Its extra parameters over the baselines come almost entirely from the per-token Query, Gate, and Output projections in HCA that preserve field heterogeneity during sequence readout, and its added FLOPs come from per-domain encoding of long behavior histories. These results support RecFormer's design of tailoring sequence modeling and feature interaction to different behavior domains and feature types, enabling more effective use of behavioral information within a unified backbone.

\subsection{Ablation Study}
\label{sec:ablation}

Table~\ref{tab:ablation} summarizes the ablation of the Tokenizer and the rotary embedding designs, with $\Delta$AUC given as the loss incurred when the listed component is removed, relative to the full design. Table~\ref{tab:target-aware} compares the sequence encoder designs, including DASE and TASE, and the Sequence Decoder designs, with $\Delta$AUC given as the loss incurred when the listed component is removed or replaced.

\begin{table}[h]
  \caption{Ablation on the Tokenizer and rotary embedding designs.}
  \label{tab:ablation}
  \centering
  \footnotesize
  \setlength{\tabcolsep}{3.6pt}
  \begin{tabular}{@{}llc@{}}
    \toprule
    Module & Setting & $\Delta$AUC \\
    \midrule
    \multirow{2}{*}{Non-Seq Tokenizer}
    & w/o Value-aware Group-wise Tokenizer & -0.04pp \\
    & w/o Auto-Split Residual Enhancement & -0.10pp \\
    \midrule
    Seq Tokenizer & w/o Seq LocalMix & -0.04pp \\
    \midrule
    \multirow{3}{*}{Rotary Embedding}
    & w/o RoPE & -0.04pp \\
    & w/o RoTE & -0.08pp \\
    & w/o RoPE + RoTE & -0.13pp \\
    \bottomrule
  \end{tabular}
\end{table}

\paragraph{\textbf{Tokenizer}}
Table~\ref{tab:ablation} shows that tokenization choices on both sides meaningfully affect ranking quality. For non-sequential fields, removing the value-aware grouping and falling back to a uniform Group-wise Tokenizer costs 0.04pp, as uniform grouping restricts capacity for key features and prevents interaction across fixed groups; removing Auto-Split Residual Enhancement alone costs 0.10pp, pointing to learnable cross-group combinations as the primary bottleneck in building Non-Seq Tokens. On the sequence side, removing Seq LocalMix costs 0.04pp, since encoding each behavior independently misses the short-range continuity that mixing neighboring events provides before sequence attention. Preserving field heterogeneity for non-sequential inputs and local context for raw histories gives the unified backbone a stronger starting representation.

\paragraph{\textbf{Rotary Embedding}}
Table~\ref{tab:ablation} also evaluates an ablation of the rotary embedding on the 1B backbone with 12K-length sequences, relative to the full design that combines RoPE with multi-granularity RoTE. Removing RoPE costs 0.04pp, showing that the ordinal position of a behavior still carries information even when physical time is available. Removing RoTE costs a larger 0.08pp, since physical time reflects behavioral change more directly than ordinal order alone. Removing both costs 0.13pp, larger than either individual drop, indicating that ordinal position and physical time are complementary rather than redundant.

\begin{table}[h]
  \caption{Ablation of the sequence encoder and Sequence Decoder readout designs. U and I denote the FLOPs of the user-side and candidate-side computation, respectively. Per-sample FLOPs (U + I) is the cost of scoring a single candidate, and Per-request FLOPs (U + 150I) is the cost of scoring all candidates of a request, where U is shared across candidates, 150 candidates per request.}
  \label{tab:target-aware}
  \centering
  \footnotesize
  \setlength{\tabcolsep}{2.6pt}
  \begin{tabular}{@{}llccccc@{}}
    \toprule
    Module & Setting & $\Delta$AUC & U & I & \begin{tabular}[b]{@{}c@{}}Per-\\sample\end{tabular} & \begin{tabular}[b]{@{}c@{}}Per-\\request\end{tabular} \\
    \midrule
    \multicolumn{2}{@{}l}{RecFormer (full)} & -- & 5.50G & 3.52G & 9.02G & 533.50G \\
    \midrule
    \multirow{5}{*}{Sequence Encoder} & w/o DASE & -0.22pp & 0.34G & 3.52G & 3.86G & 528.34G \\
    & DASE $\rightarrow$ Full SA & -0.04pp & 6.24G & 3.52G & 9.76G & 534.24G \\
    & DASE $\rightarrow$ Sparse SA & -0.05pp & 3.14G & 3.52G & 6.66G & 531.14G \\
    & w/o TASE & -0.07pp & 5.50G & 2.47G & 7.97G & 376.00G \\
    & TASE $\rightarrow$ Target-Aware & -0.02pp & 0 & 8.98G & 8.98G & 1347.00G \\
    \midrule
    \multirow{3}{*}{Sequence Decoder} 
    & HCA $\rightarrow$ Token-as-Head & -0.05pp & 5.50G & 3.06G & 8.56G & 464.50G \\
    & HCA $\rightarrow$ Shared Cross-Attn & -0.05pp & 5.50G & 3.52G & 9.02G & 533.50G \\
    & TokenMixing $\rightarrow$ Full SA & -0.11pp & 5.50G & 4.00G & 9.50G & 605.50G \\
    \bottomrule
  \end{tabular}
\end{table}

\paragraph{\textbf{DASE}}
Sparse primary ad histories can contain relevant signals far apart, whereas longer auxiliary histories carry more weakly related events. Removing DASE causes the largest drop in AUC of 0.22pp in Table~\ref{tab:target-aware}, which shows the importance of modeling dependencies among behaviors before readout. Removing DASE also reduces per-sample FLOPs by about 57\% (from 9.02G to 3.86G), but per-request FLOPs fall by only about 1\% (from 533.50G to 528.34G). This gap shows that DASE's candidate-independent user-side computation is effectively amortized across the 150 candidates in each request. Using full self-attention across all domains raises user-side computation yet yields 0.04pp lower AUC than DASE, while using sparse attention throughout lowers computation at a 0.05pp loss. Broader attention coverage alone does not guaranty better sequence utilization, supporting domain-aware sequence modeling when combining heterogeneous behavior histories for ranking.

\paragraph{\textbf{TASE}}
Table~\ref{tab:target-aware} further compares the designs from the perspective of target awareness. Injecting the candidate directly into the raw-sequence self-attention (TASE $\rightarrow$ Target-Aware) also loses 0.02pp, and makes the sequence states candidate-dependent so that they can no longer be shared, raising the request FLOPs from 533.50G to 1347.00G. Perceiving the candidate through the Seq Memory Tokens therefore attains the highest quality of the three at about 40\% of the request cost of the target-aware alternative. We attribute this advantage to memory compression, which allows interaction across sequences through the Seq Memory Tokens while avoiding the excessive noise of direct cross sequence interaction among the raw sequences.

\paragraph{\textbf{Sequence Decoder}}
As shown in Table~\ref{tab:target-aware}, sharing the projections across Non-Seq Tokens loses 0.05pp at the same FLOPs, and the token-as-head readout loses the same 0.05pp while lowering the candidate-side FLOPs by about 13\%. HCA therefore improves quality over the shared baseline without additional cost. Unlike the token-as-head readout, it preserves field heterogeneity while keeping the multi-head readout, so that each token gathers sequence evidence from several subspaces instead of a single one. In the feature-interaction step, replacing the parameter-free TokenMixing with full self-attention among the Non-Seq Tokens loses 0.11pp and raises the candidate-side FLOPs from 3.52G to 4.00G (about 14\%). Parameter-free token mixing is therefore better suited than self-attention to modeling heterogeneous tokens.

\usetikzlibrary{arrows.meta}
\definecolor{ourc}{HTML}{E76F51}     
\definecolor{ourdark}{HTML}{C24E2E}  
\definecolor{basec}{HTML}{264653}    
\definecolor{stageA}{HTML}{2A9D8F}   
\definecolor{stageB}{HTML}{E9C46A}
\definecolor{stageC}{HTML}{F4A261}
\definecolor{axisc}{HTML}{3A3A3A}
\definecolor{gridc}{HTML}{E9E9E9}
\definecolor{annoc}{HTML}{7A7A7A}
\definecolor{extc}{HTML}{457B9D} 
\pgfplotsset{
  scalepanel/.style={
    scale only axis, width=\linewidth-30pt, height=3.0cm,
    axis x line*=bottom, axis y line*=left,
    axis line style={draw=axisc, line width=0.6pt},
    every tick/.style={draw=axisc, line width=0.5pt},
    tick align=outside, major tick length=2.5pt,
    ymajorgrids=true, xmajorgrids=false,
    major grid style={draw=gridc, line width=0.45pt},
    tick label style={font=\scriptsize, text=axisc},
    label style={font=\footnotesize, text=axisc},
    xlabel style={yshift=3pt}, ylabel style={yshift=-5pt},
    ylabel={$\Delta$AUC (pp)},
    clip=false,
    legend style={draw=none, fill=none, font=\scriptsize, text=axisc,
                  inner sep=1pt, row sep=-1.5pt, legend cell align=left},
  },
  ourline/.style={color=ourc, line width=1.4pt, mark=*, mark size=2.0pt,
                  mark options={fill=ourc, draw=white, line width=0.6pt, solid}},
  baseline/.style={color=basec, line width=1.1pt, densely dashed, mark=square*, mark size=1.7pt,
                   mark options={fill=white, draw=basec, line width=0.8pt, solid}},
}
\tikzset{
  vlabel/.style={font=\scriptsize, inner sep=1pt},
  stagelabel/.style={font=\scriptsize\itshape, text=axisc!85, align=center, inner sep=1pt},
}

\begin{figure*}[t]
  \centering
  \begin{subfigure}[t]{0.49\textwidth}
    \centering
    \begin{tikzpicture}
      \begin{axis}[
        scalepanel,
        xmin=-0.4, xmax=12.4, ymin=-0.02, ymax=0.55,
        xtick={0.1,1.2,2.3,3.3,5.2,8.0,11.5},
        xticklabels={0.1,1.2,2.3,3.3,5.2,8.0,11.5},
        ytick={0,0.1,0.2,0.3,0.4,0.5},
        yticklabels={0,0.1,0.2,0.3,0.4,0.5},
        xlabel={Dense parameters (B)},
        legend style={at={(0.02,1.02)}, anchor=north west},
      ]
        \addplot[draw=none, fill=ourc, fill opacity=0.13, forget plot] coordinates {
          (0.1,0) (1.2,0.06) (2.3,0.09) (3.3,0.11) (5.2,0.12)
          (5.2,0.21) (3.3,0.18) (2.3,0.15) (1.2,0.10) } -- cycle;
        \addplot[annoc, line width=0.7pt, dash pattern=on 2.5pt off 1.5pt, forget plot,
                 domain=1.1:12.2, samples=60, smooth]
          {0.1005 + 0.1527*log10(x/1.1)};
        \addplot[baseline] coordinates {
          (0.1,0) (1.2,0.06) (2.3,0.09) (3.3,0.11) (5.2,0.12)
        };
        \addlegendentry{MixFormer (One-Epoch)}
        \addplot[ourline] coordinates {
          (0.1,0) (1.2,0.10) (2.3,0.15) (3.3,0.18) (5.2,0.21) (8.0,0.23) (11.5,0.25)
        };
        \addlegendentry{RecFormer (One-Epoch)}
        \addplot[color=extc, line width=1.1pt, densely dashed, mark=diamond*, mark size=2.6pt,
                 mark options={fill=extc, draw=white, line width=0.5pt, solid}]
          coordinates {(1.2,0.25) (11.5,0.46)};
        \addlegendentry{RecFormer (Multi-Epoch)}
        \node[vlabel, text=ourdark, anchor=south east, xshift=2pt, yshift=1.5pt] at (axis cs:1.2,0.10) {+0.10};
        \node[vlabel, text=ourdark, anchor=south east, xshift=1pt, yshift=1.5pt] at (axis cs:2.3,0.15) {+0.15};
        \node[vlabel, text=ourdark, anchor=south east, xshift=1pt, yshift=1.5pt] at (axis cs:3.3,0.18) {+0.18};
        \node[vlabel, text=ourdark, anchor=south, yshift=2pt] at (axis cs:5.2,0.21) {+0.21};
        \node[vlabel, text=ourdark, anchor=south, yshift=2pt] at (axis cs:8.0,0.23) {+0.23};
        \node[vlabel, text=ourdark, anchor=south, yshift=2pt] at (axis cs:11.5,0.25) {+0.25};
        \node[vlabel, text=basec, anchor=north west, xshift=-1pt, yshift=-2pt] at (axis cs:1.2,0.06) {+0.06};
        \node[vlabel, text=basec, anchor=north, xshift=1pt, yshift=-2.5pt] at (axis cs:2.3,0.09) {+0.09};
        \node[vlabel, text=basec, anchor=north west, xshift=1.5pt, yshift=-2pt] at (axis cs:3.3,0.11) {+0.11};
        \node[vlabel, text=basec, anchor=north, yshift=-2.5pt] at (axis cs:5.2,0.12) {+0.12};
        \node[vlabel, text=extc!80!black, anchor=west, xshift=3pt, yshift=-1pt] at (axis cs:1.2,0.25) {+0.25};
        \node[vlabel, text=extc!80!black, anchor=south east, xshift=-1pt, yshift=1pt] at (axis cs:11.5,0.46) {+0.46};
      \end{axis}
    \end{tikzpicture}
    \caption{Dense Scaling}
    \label{fig:dense-scaling}
  \end{subfigure}\hfill
  \begin{subfigure}[t]{0.49\textwidth}
    \centering
    \begin{tikzpicture}
      \begin{axis}[
        scalepanel,
        xmin=-400, xmax=12600, ymin=0, ymax=0.55,
        scaled x ticks=false,
        xtick={0,1000,2000,4000,6000,8000,12000},
        xticklabels={0,1k,2k,4k,6k,8k,12k},
        x tick label style={rotate=40, anchor=north east, inner sep=1pt},
        ytick={0,0.1,0.2,0.3,0.4,0.5},
        yticklabels={0,0.1,0.2,0.3,0.4,0.5},
        xlabel={Behavior sequence length},
        legend style={at={(0.02,1.0)}, anchor=north west},
      ]
        \addplot[draw=none, fill=ourc, fill opacity=0.13, forget plot] coordinates {
          (0,0) (1000,0.14) (2000,0.20) (4000,0.24) (6000,0.27) (8000,0.29) (12000,0.31)
          (12000,0.49) (8000,0.44) (6000,0.39) (4000,0.32) (2000,0.25) (1000,0.17) } -- cycle;
        \addplot[baseline] coordinates {
          (0,0) (1000,0.14) (2000,0.20) (4000,0.24) (6000,0.27) (8000,0.29) (12000,0.31)
        };
        \addlegendentry{MixFormer}
        \addplot[ourline] coordinates {
          (0,0) (1000,0.17) (2000,0.25) (4000,0.32) (6000,0.39) (8000,0.44) (12000,0.49)
        };
        \addlegendentry{RecFormer}
        \node[vlabel, text=ourdark, anchor=south east] at (axis cs:1000,0.175) {+0.17};
        \node[vlabel, text=ourdark, anchor=south east] at (axis cs:2000,0.255) {+0.25};
        \node[vlabel, text=ourdark, anchor=south east] at (axis cs:4000,0.325) {+0.32};
        \node[vlabel, text=ourdark, anchor=south east] at (axis cs:6000,0.395) {+0.39};
        \node[vlabel, text=ourdark, anchor=south east] at (axis cs:8000,0.445) {+0.44};
        \node[vlabel, text=ourdark, anchor=south, yshift=2pt] at (axis cs:12000,0.49) {+0.49};
        \node[vlabel, text=basec, anchor=north west] at (axis cs:1000,0.135) {+0.14};
        \node[vlabel, text=basec, anchor=north west] at (axis cs:2000,0.195) {+0.20};
        \node[vlabel, text=basec, anchor=north west] at (axis cs:4000,0.235) {+0.24};
        \node[vlabel, text=basec, anchor=north west] at (axis cs:6000,0.265) {+0.27};
        \node[vlabel, text=basec, anchor=north west] at (axis cs:8000,0.285) {+0.29};
        \node[vlabel, text=basec, anchor=north] at (axis cs:12000,0.30) {+0.31};
      \end{axis}
    \end{tikzpicture}
    \caption{Sequence Scaling}
    \label{fig:seq-scaling}
  \end{subfigure}
  \caption{Scaling behavior of RecFormer. (a) Dense Scaling: AUC gain versus the Dense parameter count (0.1B to 11.5B), with the behavior sequence length fixed at 12K. (b) Sequence Scaling: AUC gain versus behavior sequence length for RecFormer and MixFormer, both with 1.1B Dense parameters.}
  \label{fig:scaling}
\end{figure*}
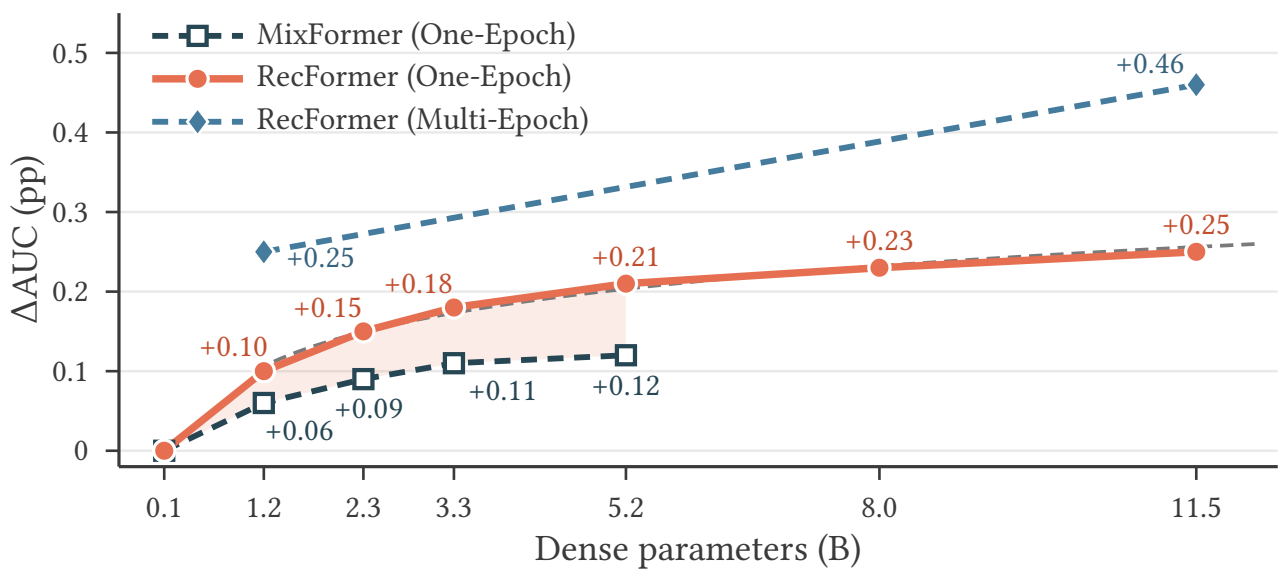
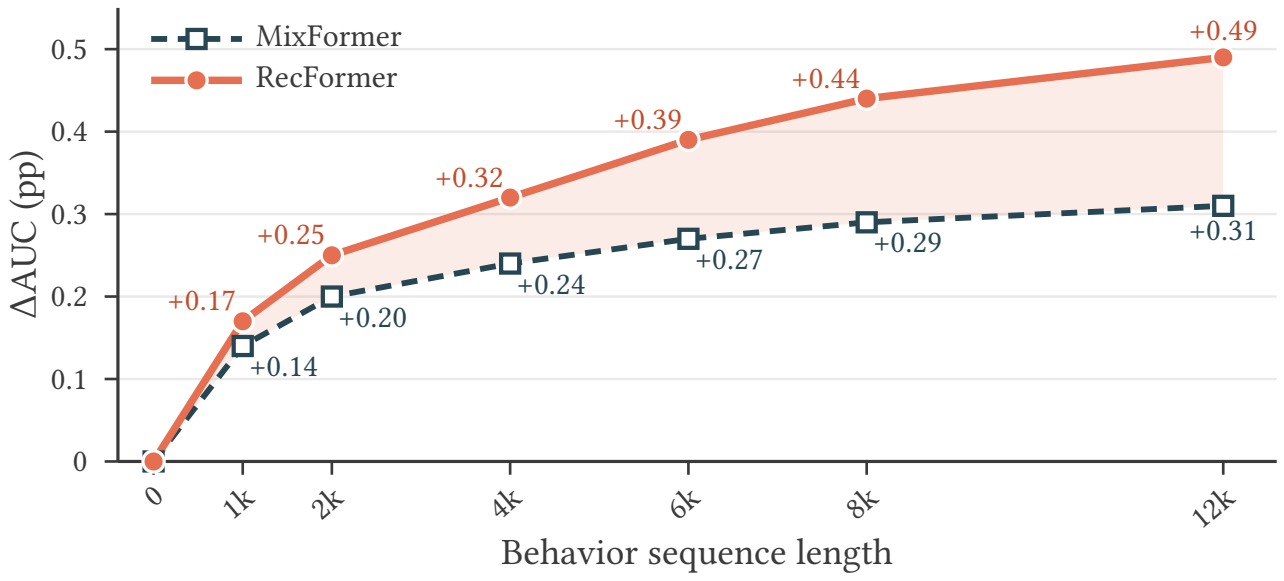
\subsection{Scaling Behavior}
\label{sec:scaling}

\paragraph{\textbf{Dense Scaling.}}
We scale RecFormer from 0.1B to 11.5B dense parameters under aligned data and training settings by expanding hidden width, block depth, and expert capacity. In Figure~\ref{fig:dense-scaling}, single-epoch AUC climbs steadily along a log-linear trend across the full parameter range, showing that scaling within the compact space of Non-Seq and Seq Memory Tokens consistently translates into stronger feature interaction. A single pass over the data still leaves the largest backbones under-converged. Extending training to multiple epochs widens the advantage of the 11.5B model over the 1.2B model in Figure~\ref{fig:dense-scaling}, confirming that larger dense capacity continues to absorb additional training signal and provides real headroom for offline teacher scaling.

\paragraph{\textbf{Sequence Scaling.}}
Holding dense capacity fixed, we extend four-domain behavior histories up to 12{,}000 events and compare RecFormer with MixFormer in Figure~\ref{fig:seq-scaling}. Both models benefit from longer histories, yet their trajectories diverge as sequence length grows. MixFormer begins to flatten at longer horizons, whereas RecFormer keeps climbing and steadily widens its lead. The candidate reads the raw histories directly, and sequences from different domains meet only through this candidate-side readout, so as histories lengthen the additional events have a limited path to combine across domains. RecFormer instead encodes each domain according to its noise structure in DASE and condenses it into Seq Memory Tokens, which exchange information across domains before the Sequence Decoder reads them, allowing additional historical events to remain informative at ultra-long lengths.


\begin{table}[h]
  \caption{Teacher distillation. Gains are relative to the production baseline.}
  \label{tab:distill}
  \centering
  \footnotesize
  \setlength{\tabcolsep}{4pt}
  \begin{tabular}{@{}lcc@{}}
    \toprule
    Setting & $\Delta$AUC \\
    \midrule
    Student(Production baseline) & -- \\
    Teacher & +0.29pp  \\
    Student + Logit distillation & +0.14pp  \\
    Student + Multi-channel distillation & +0.31pp  \\
    \bottomrule
  \end{tabular}
\end{table}

\begin{table*}[t]
  \caption{Online A/B test results on Weixin Video Accounts Ads pCVR. Dense denotes the Dense parameter scale, and Sequence denotes the behavior sequence length. GFLOPs/sample reports the inference cost of scoring one candidate for both the offline teacher and the online student, while GFLOPs/request reports the online student's cost of scoring all candidates in one request. Each student is compared with the student in the row above: $\Delta$AUC and $\Delta$GMV report its gains over the previously deployed model, and QPS and p99 latency are measured on the same serving hardware (higher QPS and lower latency are better). MFU is the model FLOPs utilization of the serving GPU under the indicated inference precision.}
  \label{tab:online}
  \centering
  \small
  \setlength{\tabcolsep}{2.8pt}
  \begin{tabular}{@{}l cccc ccccccccc@{}}
    \toprule
    \multirow{2}{*}{Model} & \multicolumn{3}{c}{Offline Teacher} & \multirow{2}{*}[\dimexpr-1ex-2.625bp\relax]{\shortstack{Distillation\\Strategy}} & \multicolumn{9}{c}{Online Student} \\
    \cmidrule(lr){2-4} \cmidrule(l){6-14}
    & Dense & Sequence & \(\vcenter{\hbox{\shortstack{GFLOPs/\\sample}}}\) & & Dense & Sequence & \(\vcenter{\hbox{\shortstack{GFLOPs/\\sample}}}\) & \(\vcenter{\hbox{\shortstack{GFLOPs/\\request}}}\) & $\Delta$AUC & $\Delta$GMV & QPS & MFU & \(\vcenter{\hbox{\shortstack{Latency\\(p99, ms)}}}\) \\
    \midrule
    MixFormer & -- & -- & -- & -- & 1.1B & 12K & 2.34 & 300.34 & -- & -- & 323 & 42\% & 63 \\
    RecFormer & 11.5B & 12K & 28.91 & Logit & 1.1B & 12K & 7.50 & 305.50 & +0.37pp & +2.16\% & 324 & 35\% & 56 \\
    RecFormer & 11.5B & 12K & 28.91 & Multi-channel & 3.5B & 12K & 10.89 & 420.64 & +0.38pp & +3.12\% & 370 & 34\% & 66 \\
    \bottomrule
  \end{tabular}
\end{table*}

\subsection{Knowledge Distillation}
\label{sec:distill-exp}
Table~\ref{tab:distill} compares the teacher and the distilled students against the production baseline. Since this experiment is designed to ablate the gains of different distillation methods, the production baseline and all distillation variants are built on the same 1B student model trained for 2 epochs, all sharing a teacher trained for 4 epochs. With this shared teacher, logit distillation alone improves student AUC by +0.14pp, whereas multi-channel distillation improves it by +0.31pp, surpassing even the teacher itself, which gains +0.29pp over the same baseline. Details on the teacher training are provided in Appendix~\ref{app:teacher-epoch}. 

Multi-channel distillation outperforms logit distillation because the two channels carry complementary information. Logit distillation only aligns the student's predictions with the teacher's final decisions; the hidden-state channel additionally transfers the intermediate knowledge, namely the cross interactions between the user and the behavior sequence, which underlies these predictions but is invisible in the soft labels.

The distilled student even slightly surpasses its teacher, echoing born-again networks~\cite{furlanello2018bornneuralnetworks}, where students trained on soft targets can exceed their teachers. We attribute this gain to two sources. First, training the logit and hidden-state channels jointly with the hard-label objective widens the information channel: the hard labels supervise only the final decision, the soft labels align the student's predictions with the teacher's, and the hidden states additionally convey the teacher's intermediate knowledge. Second, the soft labels reduce the variance of the training signal. A hard label is 0 or 1 and comes from a single observation, so two nearly identical samples can receive opposite labels. The soft labels replace it with the teacher's probability, such as 0.7 instead of 1, so that similar samples receive similar targets. Menon et al.~\cite{pmlr-v139-menon21a} show that training on such smoothed targets reduces the variance of the empirical risk estimate and Zhou et al.~\cite{zhou2021rethinking} further show that soft labels act as a regularizer on the student.


\subsection{Online A/B Test}
\label{sec:online}

We deploy RecFormer in the production Weixin Video Accounts Ads pCVR ranking service and evaluate it through user-level randomized A/B tests under identical retrieval, candidate sets, and serving policies, as summarized in Table~\ref{tab:online}. The first upgrade replaces MixFormer-1.1B with RecFormer-1.1B while holding the student at 1.1B Dense parameters and the behavior sequence length at 12K. The backbone upgrade and logit distillation from an 11.5B teacher jointly improve AUC by +0.37pp and GMV by +2.16\% under the same serving budget. Despite using 3.2$\times$ as many FLOPs per sample, RecFormer-1.1B maintains comparable throughput (324 vs.\ 323 QPS) with the serving optimizations in Section~\ref{sec:inference-opt}, while p99 latency drops from 63 ms to 56 ms. This configuration was rolled out to all traffic in September 2026.

The second upgrade scales the student from 1.1B to 3.5BA1.9B and switches from logit to multi-channel distillation, keeping the 11.5B teacher and the 12K sequence length fixed. Relative to RecFormer-1.1B, this configuration improves AUC by +0.38pp and GMV by +3.12\% in a 20\% online A/B test. The online test measures the joint benefit of the larger student and multi-channel distillation but does not isolate their individual contributions. Scaling the student also changes the throughput--latency trade-off. Per-sample compute rises from 7.50 to 10.89 GFLOPs, but the 3.5BA1.9B configuration with layer-aware FP8 inference increases throughput from 324 to 370 QPS. At the same time, p99 latency rises from 56 ms to 66 ms but remains within the production budget. This trade-off enabled full-traffic rollout in November 2026. The lower MFU of the 3.5BA1.9B model is due to the higher peak throughput of its deployment platform. Because RecFormer-3.5BA1.9B was evaluated on a different inference GPU from MixFormer-1.1B and RecFormer-1.1B, its MFU is not directly comparable with theirs.

Taken together, the two online experiments show that RecFormer's ranking improvements translate into GMV gains in production. The first upgrade delivers gains without increasing the dense parameter count or sequence length, while the second shows that a larger student combined with multi-channel distillation can deliver further gains. The larger model also achieves higher serving throughput with layer-aware FP8 inference, although its p99 latency increases. That latency remains within the production budget, showing that model scaling can deliver additional business value when paired with a serving configuration that meets operational constraints.


\section{Conclusion}
\label{sec:conclusion}

RecFormer brings sequence modeling, feature interaction, and training and serving execution into a single co-designed architecture for industrial advertising ranking. It matches each computation to input structure, avoiding both uniform operators over heterogeneous inputs and bidirectional interaction over full raw sequences. After condensing long histories into a Personalized Memory Summary Sequence, each block uses DASE for candidate-independent raw sequence encoding, TASE to update the compact memory summaries with Non-Seq Tokens, and the Sequence Decoder to read both raw sequences and memory summaries for heterogeneous feature interaction. Aligning this model structure with the execution graph and transferring teacher scaling gains through distillation avoids major training bottlenecks while allowing candidate-independent sequence states to be reused across hundreds of candidates online.

Across public benchmarks and a large-scale industrial dataset, RecFormer outperforms both modular and unified baselines and maintains steady, unsaturated gains under Dense, Sequence, and Compute Scaling. Live A/B tests on a production advertising service further confirm consistent GMV gains across successive model upgrades. Compressing long behavior histories into compact memory before cross-token interaction, paired with execution-level co-design, makes large-scale Joint Scaling practical in real-world ranking systems.

\bibliographystyle{ACM-Reference-Format}
\bibliography{recformer}

\newpage
\appendix
\section{Multi-channel Distillation Details}
\label{app:distill}

The training procedure is illustrated in Figure~\ref{fig:distill} of Section~\ref{sec:distillation}. The teacher is run once over the training data to produce its logits and mean-pooled hidden state, which are written to a cache. The student then reads these cached targets and jointly optimizes the three channels of Eq.~\eqref{eq:distill-loss}, namely the main-task, logit, and hidden-state channels, on top of a shared backbone.

The logit channel supervises the student's prediction with the teacher's soft labels,
\begin{equation}\label{eq:kd}
\mathcal{L}_{\mathrm{KD}} = \sum_{b=1}^{B}\sum_{k=1}^{K} m_{b,k}\left[p^{T}_{b,k}\log\frac{\tilde{p}^{T}_{b,k}}{\tilde{p}^{S}_{b,k}} + \left(1-p^{T}_{b,k}\right)\log\frac{1-\tilde{p}^{T}_{b,k}}{1-\tilde{p}^{S}_{b,k}}\right],
\end{equation}
where $b$ indexes the samples in a batch, $k$ indexes the tasks, $m_{b,k}$ is a mask that marks valid tasks, $p^{T}_{b,k}$ is the teacher soft label, and $p^{S}_{b,k}$ is the student prediction. $\tilde{p}^{T}_{b,k}$ and $\tilde{p}^{S}_{b,k}$ are the clipped probabilities $\mathrm{clip}(p)=\min\left(\max\left(p,\varepsilon\right),1-\varepsilon\right)$ with $\varepsilon=10^{-7}$, which keeps both logarithms finite.

The hidden-state channel aligns the student's hidden states with the cached teacher hidden state $t\in\mathbb{R}^{d_T}$. The teacher hidden state is the mean pooling of its tokens, which serves two purposes: it keeps the cache small, since only one vector per sample is stored, and it provides a summary of all teacher tokens. 

Let $X$ denote all student tokens and $\mu$ their mean-pooled vector. A learnable query $q_0$ is refined by two stacked cross-attention decoders over $X$, $q_1=D_1(q_0,X)$ and $q_2=D_2(q_1,X)$. Each output is added to $\mu$ and projected into the teacher's hidden space by an independent LayerNorm and linear layer,
 \begin{equation} h_1=W_1\,\mathrm{LN}_1(q_1+\mu),\qquad h_{2}=W_{2}\,\mathrm{LN}_{2}(q_2+\mu). \end{equation} 

Both are aligned with the mean-pooled teacher hidden state $t$,
\begin{equation}\label{eq:hidden}
\begin{split}
\mathcal{L}_{\mathrm{hidden}} &= \beta\,\ell\left(h_{1}, t\right) + \ell\left(h_{2}, t\right),\\
\ell(s,t) &= \mathrm{SmoothL1Mean}(s,t) + \alpha\left(1-\cos(s,t)\right).
\end{split}
\end{equation}

The SmoothL1 term matches the magnitude of the teacher hidden state, and the cosine term matches its direction; this combination follows the feature-distillation losses used in \cite{shang2024theia} and \cite{ranzinger2024amradio}. We set $\alpha=0.5$ and $\beta=0.3$, which down-weights the first-layer branch $h_{\mathrm{1}}$ because the second-layer decoder output $h_{\mathrm{2}}$ carries higher-level information. At serving time, the query decoders, the projection layers, and the Distill Tower are all removed; only the backbone and the main-task tower are kept.

\section{System Implementation Details}
\label{app:system}

This appendix supplements the optimizations of Section~\ref{sec:system} with implementation details that are not covered in the main text.

\subsection{Agentic Kernel Fusion}
\label{app:kernel-fusion}

\begin{figure*}[t]
  \centering
  \includegraphics[width=\textwidth]{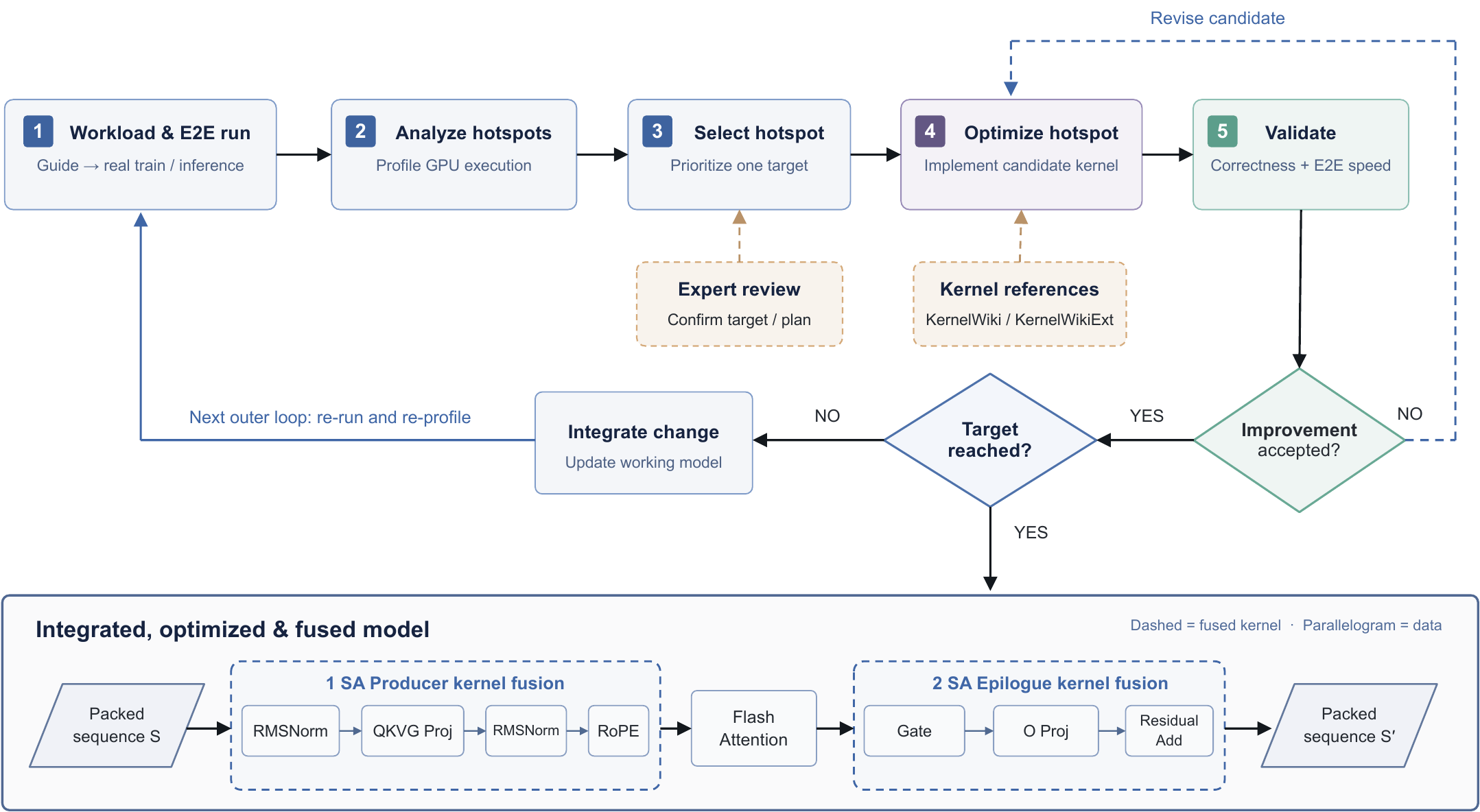}
  \caption{Overview of Agentic Kernel Fusion. The outer loop runs the training procedure, profiles performance, and selects hotspots, with human expert review when necessary, while the inner loop rewrites each hotspot into a fused kernel and integrates it only after correctness verification and end-to-end performance evaluation.}
  \label{fig:agentic}
\end{figure*}

Agentic Kernel Fusion organizes operator fusion into a closed loop of five steps (run, locate, rewrite, verify, and integrate, shown in Figure~\ref{fig:agentic}) and runs it on the real training procedure, so that fusion decisions follow measured cost rather than manual inspection. Optimization proceeds through two nested loops. The outer loop runs the complete training procedure, profiles performance, and selects a hotspot, consulting human experts when necessary; once a rewritten kernel passes verification, it is integrated into the working model, the run starts again, and the search continues until the target is reached. The inner loop implements candidate kernels for the current hotspot: the design can follow expert advice, and an implementation can refer to kernel references. A candidate is verified independently for numerical correctness and end-to-end performance, and one that fails is revised according to the results and evaluated again.

Manual kernel fusion usually covers only a few individual operators, such as RMSNorm and projection. Taking the hybrid self-attention of DASE as an example, agentic optimization fuses the operators before and after attention at three levels. At the data level, the sequences of multiple behavior domains are packed into one and keep their respective boundaries. The DASE attention prologue (Producer Kernel) then fuses normalization, projection, and the rotary embeddings, generating the packed Q/K/V consumed by a single FlashAttention call. Finally, the DASE Epilogue fuses attention gating, output projection, and residual addition, so that the sequences remain independent of each other. In all cases, the fusion acts on three aspects: lowering kernel launch and scheduling overhead, reducing the memory traffic of intermediate results, and improving GPU compute utilization by enlarging the parallel scale of a single computation.

\subsection{Sparse Compilation Optimization}
\label{app:sparse-compile}

\begin{figure*}[t]
  \centering
  \includegraphics[width=\textwidth]{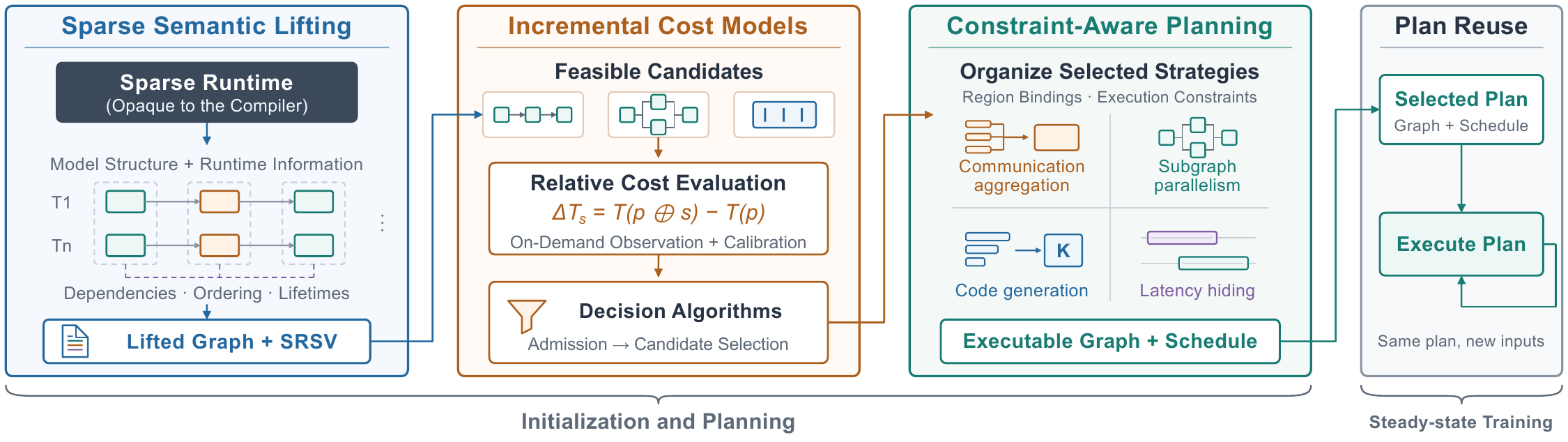}
  \caption{Workflow of SparseLift. Sparse semantic lifting, the incremental cost model, and the constraint-aware planner sequentially produce an executable graph and schedule at initialization, and the resulting plan is executed repeatedly with new inputs during steady-state training.}
  \label{fig:sparse-workflow}
\end{figure*}

SparseLift expands the cross-table optimization scope by recovering sparse semantics from the model, and uses the recovered execution relations to judge the benefit of each strategy and to organize scheduling. As shown in Figure~\ref{fig:sparse-workflow}, it consists of three components: sparse semantic lifting recovers key facts about the model structure and runtime behavior; the incremental cost model selects strategies according to the cost change of each candidate relative to the current plan; and the constraint-aware planner organizes the selected strategies into four graph transformations and a schedule.

Communication aggregation flattens and packs the data of all tables by destination rank and splits it by element counts, which supports different dimensions while recovering the per-table layout, and reduces the four categories of collective communication across $N$ tables from $4N$ operations to 4. Subgraph parallelization partitions mutually independent per-table computations into groups, executing them serially within a group and concurrently across groups. Code generation uses table metadata and index mapping to support per-table operations of different dimensions, fusing $N$ per-table computations into a single batched computation. Latency hiding identifies legal scheduling windows from the recovered readiness, parameter-version, and lifetime constraints to issue sparse operations early and overlap them across stages and iterations. Once compiled at initialization, the generated plan is reused throughout steady-state training.

\section{Teacher Multi-epoch Training}
\label{app:teacher-epoch}

Since the teacher is much larger than the student, it requires more training epochs to converge. However, sparse embedding parameters tend to overfit when the same data is revisited over multiple epochs. To address this, we start each new epoch from the dense parameters of the previous epoch and drop the sparse parameters. This allows the dense parameters to keep improving over successive epochs, without the teacher overfitting to the sparse parameters.

\begin{table}[H]
  \caption{Multi-epoch training of the teacher and the student. Each column reports the AUC gain over its own one-epoch counterpart, so the baselines differ across columns. The distilled student is trained with multi-channel distillation applied at each epoch.}
  \label{tab:multi-epoch}
  \centering
  \footnotesize
  \setlength{\tabcolsep}{4pt}
  \begin{tabular}{@{}cccc@{}}
    \toprule
    Epochs & Teacher (11.5B) & Student (1B) & Distilled student (1B) \\
    \midrule
    2 & +0.11pp & +0.10pp & +0.03pp \\
    3 & +0.18pp & +0.13pp & -- \\
    4 & +0.21pp & +0.15pp & -- \\
    \bottomrule
  \end{tabular}
\end{table}

Table~\ref{tab:multi-epoch} reports how multi-epoch training affects the teacher and the student; note that each column is anchored at its own one-epoch counterpart, so the baselines differ across columns. The 11.5B teacher benefits substantially from more epochs, improving by +0.21pp after four epochs with diminishing marginal gains (+0.11pp, +0.07pp, and +0.03pp per epoch). The 1B student without distillation also improves with more epochs (+0.10pp at two epochs and +0.15pp at four), but saturates at around three epochs. This two-epoch student is therefore adopted as the production baseline for all distillation variants in Table~\ref{tab:distill}. With multi-channel distillation, however, additional epochs yield sharply diminishing returns for the distilled student, with a second epoch adding only +0.03pp.

This indicates that the multi-epoch benefit has been shifted from the student to the teacher: the teacher absorbs the extra epochs, and distillation transfers the resulting capability back to a single-epoch student. Placing the multi-epoch cost on the teacher has two practical benefits. First, a trained teacher can be reused by multiple students, so its multi-epoch cost is paid once rather than for each student. Second, each student is trained for only one epoch, so new student variants can be trained and evaluated faster.

\end{document}